\documentclass[sigconf,nonacm]{acmart}

\AtBeginDocument{%
  }

\setcopyright{none}
\acmDOI{}
\acmConference{}{}{}
\acmISBN{}

\usepackage{amsmath,amsfonts}
\usepackage{algorithmic}
\usepackage{graphicx}
\usepackage{subcaption}

\usepackage{textcomp}
\usepackage{xcolor}
\usepackage{enumitem}
\usepackage[ruled,vlined,linesnumbered]{algorithm2e}

\usepackage{array}

\usepackage{booktabs}
\usepackage{multirow}

\begin{document}

\title{Recall Before Glimpse: A Memory-based Device-Cloud Collaborative System for Online Video Understanding \\on Mobile Devices}

\author{Yihe Weng}
\authornote{Co-first authors.}
\affiliation{
  \institution{University of Science and Technology of China}
  \city{Hefei}
  \state{Anhui}
  \country{China}
}
\email{wyh200409@mail.ustc.edu.cn}

\author{Xichong Zhang}
\authornotemark[1]
\authornote{Project Leader.}
\affiliation{
  \institution{University of Science and Technology of China}
  \city{Hefei}
  \state{Anhui}
  \country{China}
}
\email{yyu18@mail.ustc.edu.cn}

\author{Yin Xu}
\authornote{Corresponding authors: Yin Xu (\mbox{\href{mailto:yinxu@ustc.edu.cn}{yinxu@ustc.edu.cn}}) and Mingjun Xiao (\mbox{\href{mailto:xiaomj@ustc.edu.cn}{xiaomj@ustc.edu.cn}}).}
\affiliation{
  \institution{University of Science and Technology of China}
  \city{Hefei}
  \state{Anhui}
  \country{China}
}
\email{yinxu@ustc.edu.cn}

\author{He Sun}
\affiliation{
  \department{Department of Data and Systems Engineering}
  \institution{The University of Hong Kong}
  \city{Hong Kong}
  \country{China}
}
\email{hesun@hku.hk}

\author{Luyao Gao}
\affiliation{
  \institution{University of Science and Technology of China}
  \city{Hefei}
  \state{Anhui}
  \country{China}
}
\email{luygao@mail.ustc.edu.cn}

\author{Mingjun Xiao}
\authornotemark[3]

\affiliation{
  \institution{University of Science and Technology of China}
  \city{Hefei}
  \state{Anhui}
  \country{China}
}
\email{xiaomj@ustc.edu.cn}

\renewcommand{\shortauthors}{Weng et al.}

\begin{abstract}
  Video Large Language Models (VideoLLMs) have demonstrated strong capabilities in online video understanding tasks and are increasingly deployed in mobile web applications.
  Existing edge-cloud collaborative systems select and upload query-relevant frames to cloud servers instead of transmitting the entire video stream upon query arrival.
  However, when deployed on mobile devices, these systems suffer severe performance degradation because they indiscriminately upload selected frames for every query over constrained uplink bandwidth.
  To address this challenge, this paper proposes \textit{Muse}, a memory-based device-cloud collaborative system for efficient online video understanding.
  \textit{Muse} continuously maintains a compact cloud memory of query-irrelevant visual tokens.
  For each query, \textit{Muse} first attempts to generate a response from the cloud memory and only selects and uploads additional frames from the mobile device when necessary.
  To realize this design, \textit{Muse} introduces a memory-conditioned entropy-based routing mechanism to balance accuracy and end-to-end latency and a memory-guided online Determinantal Point Process (DPP)-based frame selection mechanism to improve accuracy within a limited system cost. 
  Our evaluation shows that \textit{Muse} achieves a 1.42$\times$$\sim$1.86$\times$ speedup in end-to-end latency and a 2.01\%$\sim$6.20\% accuracy improvement over state-of-the-art edge-cloud collaborative baselines.
\end{abstract}


\maketitle

\section{Introduction}
\label{sec:introduction}
Recent advances in Video Large Language Models (VideoLLMs) have demonstrated remarkable capabilities in online video understanding, enabling users to perform diverse video understanding tasks through natural language queries~\cite{qwen25,llavavideo,videor1}.
These capabilities have fueled the rapid development of VideoLLM-powered mobile web applications, such as smart surveillance~\cite{park2026foresea,sherlock}, Unmanned Aerial Vehicle (UAV) systems~\cite{mllmuav}, and multimodal personal assistants~\cite{wu2024understanding,personalllm}.
Typically, a VideoLLM-powered online video understanding application continuously receives video streams generated at the edge and encodes the incoming video frames into visual tokens.
When a user query arrives, the application uses the VideoLLM to generate a timely and accurate response based on the visual tokens available at the time of the query~\cite{videostreaming,vst}.

Existing VideoLLM-based systems can be broadly divided into two categories.
Most works fall into the first category where systems are centrally deployed on cloud servers, and raw videos need to be offloaded to servers fully for online video understanding tasks~\cite{aks,mdp3,llavamini}.  
However, transmitting large volumes of video data to cloud servers incurs substantial communication overhead and latency.
Another category adopts suitable edge-cloud collaboration frameworks, where edges continuously process video streams by selecting and uploading some frames to cloud servers only when a user query arrives. VideoLLMs then use the frames to generate responses to user queries~\cite{qian2025edgevlm,holotrace}.
Only a few works belong to this category, primarily focusing on reducing video processing latency and selecting more important frames.
As a representative edge-cloud system, Venus~\cite{venus} continuously constructs a semantic memory on the edge and selects query-relevant frames based on the semantic similarity between the query and the edge-side semantic memory when a user query arrives.

\begin{figure}[!t]
    \centering
    \includegraphics[width=0.485\linewidth,trim=0 0 0pt 0pt,clip]{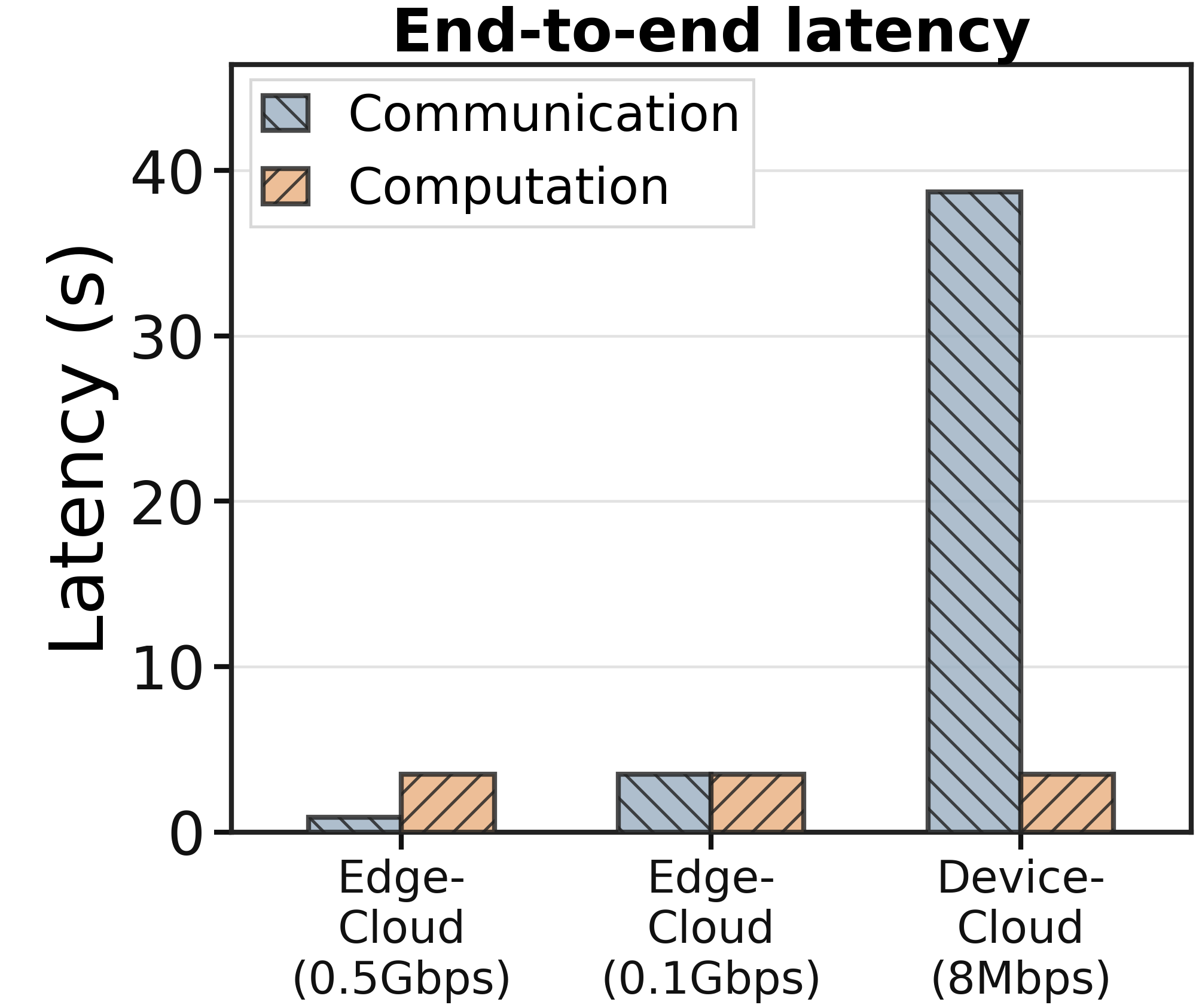}
    \hfill
    \includegraphics[width=0.485\linewidth,trim=0 0 0pt 0pt,clip]{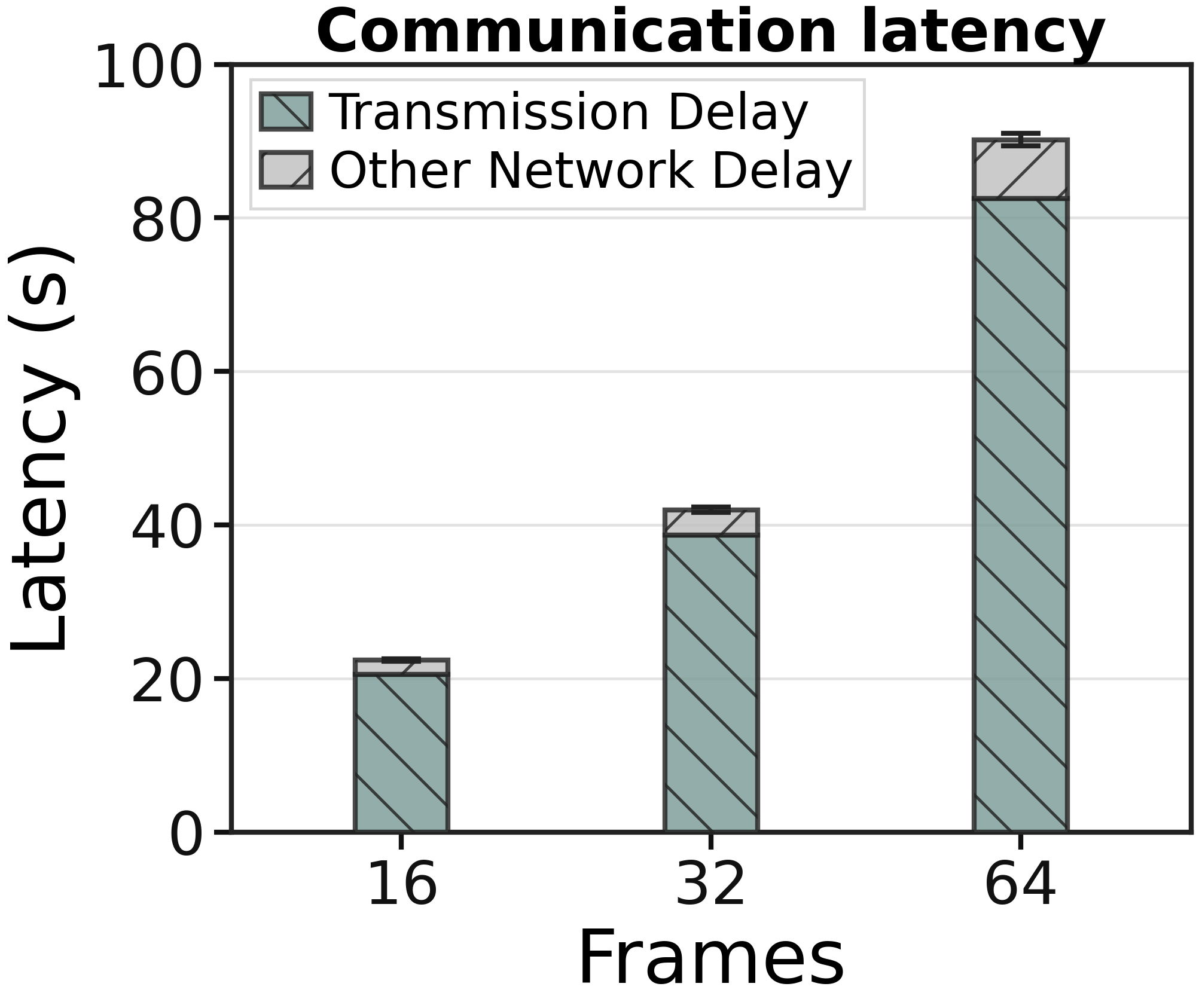}
    \caption{Latency performance of a SOTA VideoLLM-based system across device-cloud and edge-cloud settings under different uplink bandwidths and frame upload budgets.}
    \label{fig:latency-breakdown-qwen2vl}
\end{figure}

However, these existing systems cannot work well on mobile devices, where more and more real-world video streams are generated~\cite{zhou2019edgeintelligence,king2022distributed}.
This is because mobile devices often experience limited uplink bandwidth.
For example, T-Mobile reports typical upload speeds of 2$\sim$15 Mbps on 4G and 6$\sim$34 Mbps on 5G for its prepaid mobile plans~\cite{tmobile_broadband}.
To quantify this impact, we evaluate the end-to-end latency of the existing state-of-the-art method~\cite{venus} under different edge-cloud and device-cloud settings.
As shown in Fig.~\ref{fig:latency-breakdown-qwen2vl}, the device-cloud setting incurs substantially higher latency than the edge-cloud setting, with communication becoming the dominant bottleneck.
A further breakdown reveals that transmission delay dominates communication latency and increases significantly with the number of uploaded frames due to the growing volume of transmitted data.
Existing systems reduce the amount of transmitted data through frame selection.
However, indiscriminately uploading frames for every query still incurs substantial communication overhead.
This motivates us to investigate whether frame transmission is always necessary for response generation, leading to the following observation.

\begin{figure}[!t]
    \centering
    \includegraphics[width=0.485\linewidth,trim=0 0 0pt 0pt,clip]{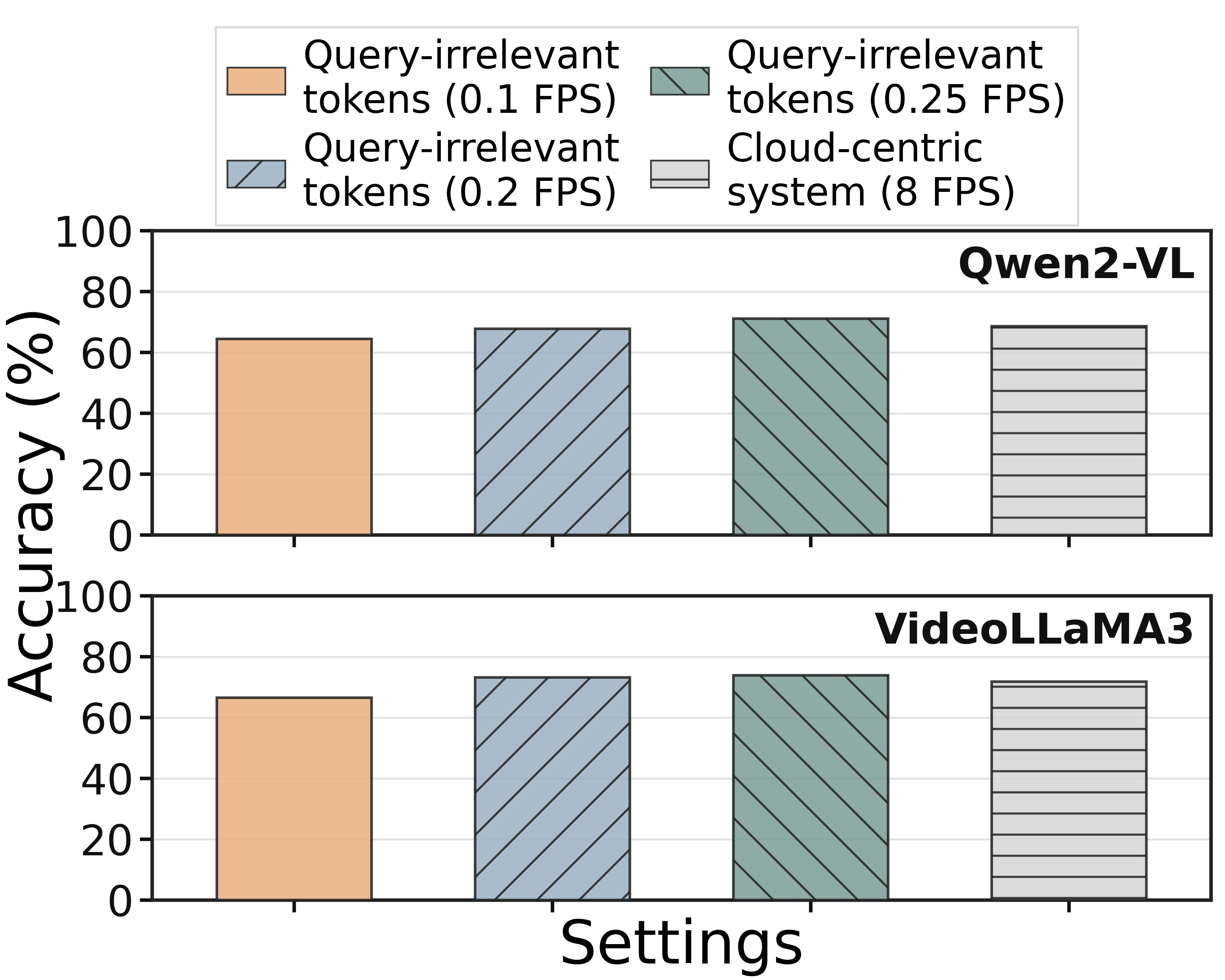}
    \hfill
    \includegraphics[width=0.485\linewidth,trim=0 0 0pt 0pt,clip]{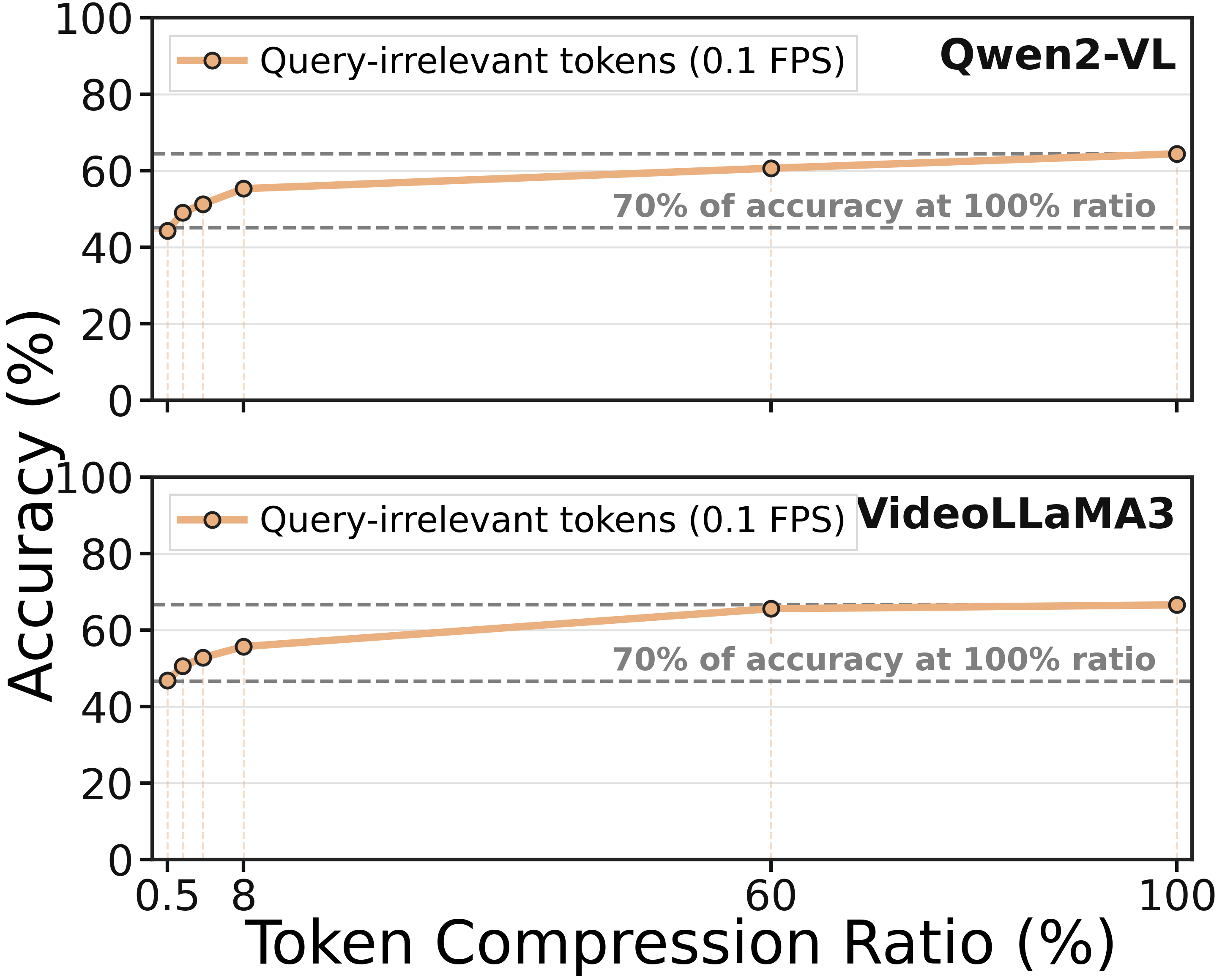}
    \caption{Response accuracy comparison between query-irrelevant visual tokens and a cloud-centric system on Video-MME (Short) using Qwen2-VL and VideoLLaMA3.}
    \label{fig:observation1}
\end{figure}

\textbf{Observation: Most online video understanding queries can be accurately answered using query-irrelevant visual tokens obtained by retaining only a small fraction of frames and applying aggressive token compression.}
We compare the query-irrelevant visual tokens with a cloud-centric system~\cite{aks} that selects query-relevant frames in terms of accuracy, measured as the fraction of queries that receive accurate responses.
As shown in Fig.~\ref{fig:observation1}, these tokens achieve accuracy comparable to that of the cloud-centric system, even when only a small fraction of frames is retained.
Moreover, they remain effective under aggressive token compression.
For example, at a frame rate of 0.1 FPS and a token compression ratio of 0.5\%, they retain approximately 70\% of the accuracy achieved without compression.
This observation implies that frame transmission need not be a mandatory step upon query arrival.
By continuously maintaining compact query-irrelevant visual tokens, systems can generate responses directly from these tokens and upload additional frames only when necessary.

Inspired by this observation, we propose a \underline{M}emory-based device-clo\underline{u}d collaborative \underline{s}ystem for \underline{e}fficient online video understanding (\textit{Muse}).
Specifically, \textit{Muse} decouples frame transmission from query response by constructing a compact cloud memory of query-irrelevant visual tokens on the fly.
Fig.~\ref{fig:overview} illustrates the high-level architecture of \textit{Muse}, which comprises two concurrent processes: memory synchronization and query response.
In the memory synchronization process, firstly, a video processing and memory updating module filters incoming video streams to retain representative frames, encodes them into query-irrelevant visual tokens, and compresses these tokens. 
The compressed tokens are then uploaded to update the cloud memory, while the original tokens and corresponding frames are retained in a device frame cache.
In the query response process, when a user query arrives, a query router first determines whether the cloud memory is adequate to generate an accurate response.
If adequate, the VideoLLM generates a response directly from the cloud memory.
Otherwise,  \textit{Muse} will further select some frames from the mobile device as the additional fine-grained visual evidence.
The selected frames are then uploaded to the cloud server, by which the VideoLLM generates a high-quality response to the user query.
However, realizing this design in device-cloud scenarios will incur two non-trivial challenges.
\textbf{First}, how to accurately assess whether the cloud memory is adequate to respond to a query?
The highly compressed query-irrelevant visual tokens in the cloud memory may provide incomplete information, causing VideoLLMs to hallucinate missing details or produce biased predictions that undermine reliable routing decisions.
To address this, \textit{Muse} introduces a memory-conditioned entropy-based routing mechanism that leverages the entropy of the VideoLLM's predictive distribution to estimate the likelihood that additional visual evidence would benefit response generation, thereby guiding routing decisions.
\textbf{Second}, how to select important frames under limited communication budgets?
Existing frame selection methods primarily rely on query-frame relevance, which may favor redundant frames while overlooking visual evidence missing from the cloud memory.
To address this challenge, \textit{Muse} introduces a memory-guided online Determinantal Point Process (DPP)-based frame selection mechanism that leverages the cloud memory to infer the missing visual evidence and selects a diverse set of frames that supplies this evidence.
The main contributions are summarized as follows:
\begin{itemize}
    \item We propose \textit{Muse}, a memory-based device-cloud collaborative system for efficient online video understanding. 
    To the best of our knowledge, \textit{Muse} is the first work to explore low-latency, high-quality VideoLLM-powered online video understanding for bandwidth-constrained mobile devices.
    
    \item We propose a memory-conditioned entropy-based routing mechanism for \textit{Muse} that dynamically determines whether additional frames are required for each query, effectively reducing latency while preserving accuracy.
    \item We design a memory-guided online DPP-based frame selection mechanism for \textit{Muse} that enables more precise localization and comprehensive coverage of important frames, improving response accuracy under a limited system cost.
    
    \item We implement and evaluate \textit{Muse} in an emulated device-cloud testbed. Our extensive evaluation shows that \textit{Muse} achieves a 1.42$\times$$\sim$1.86$\times$ speedup in end-to-end response latency and a 2.01\%$\sim$6.20\% improvement in accuracy compared to the state-of-the-art baselines.
\end{itemize}

\section{System Design}
\begin{figure}[t]
    \centering
    \includegraphics[width=\linewidth]{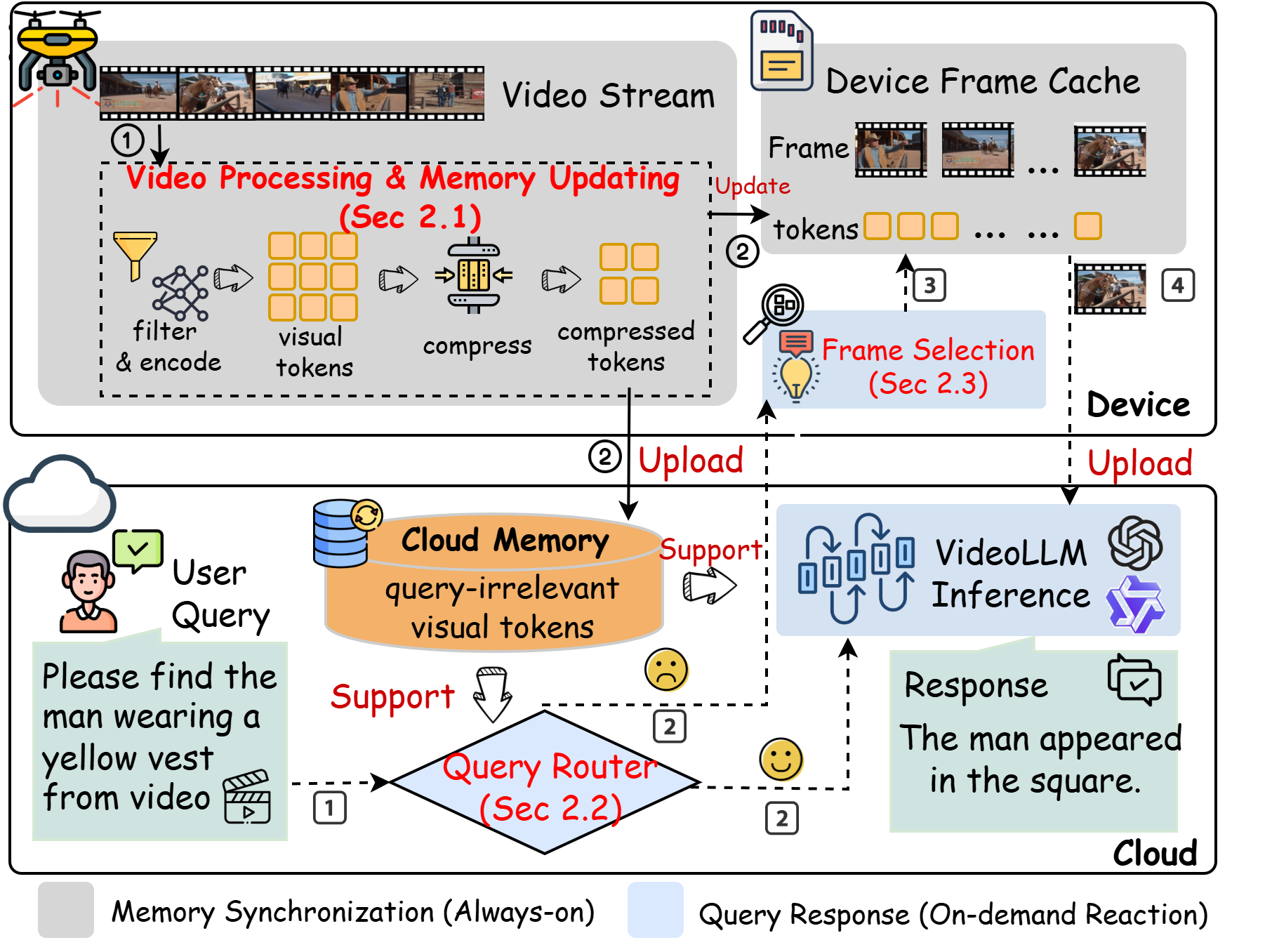}
    \vspace{-0.25in}
    \caption{High-level architecture of \textit{Muse}.}
    \label{fig:overview}
\end{figure}

In this section, we aim to design an online video understanding system for  mobile devices with two goals: (1) supporting low-latency reactions to user queries arriving at any time during video streaming; and (2) maintaining high response quality for challenging queries that require fine-grained or implicit visual evidence under a limited uplink budget.
To achieve these goals, we design \textit{Muse}, a memory-based device-cloud collaborative system for efficient online video understanding, as illustrated in Fig.~\ref{fig:overview}.
For the memory synchronization process, we implement the video processing and memory updating module in Sec.~\ref{sec:memory}.
For the query response process, we design the query router module in Sec.~\ref{sec:routing} and the frame selection module in Sec.~\ref{sec:selection}.

\subsection{Video Processing \& Memory Updating}
\label{sec:memory}
To synchronize the cloud memory, we employ two components: \textit{Video Processing} and \textit{Memory Updating}.
The former filters incoming video frames and encodes the retained frames into query-irrelevant visual tokens, while the latter compresses these tokens and synchronizes them with the cloud memory.

\subsubsection{Video Processing}
For a video stream continuously generated on the mobile device, we first process the incoming frames locally and group them into semantically stable scene units using a lightweight online scene segmentation method~\cite{eventmemagent}.
A scene unit is finalized when a scene transition is detected after the minimum duration is reached, or when a predefined maximum duration is exceeded.
We denote the $i$-th scene unit as $\pi_i$.
For each scene unit, we flatten the raw pixel values of each frame into a vector representation.
We then compute the centroid of these vectors and filter the frames to retain the one with the minimum $\ell_2$ distance to the centroid, denoted as $f_i^*$.
Next, we deploy the vision encoder and multimodal projector of the VideoLLM on the mobile device to encode each representative frame into visual tokens:
\par\begingroup
\small
\setlength{\abovedisplayskip}{-4pt}
\setlength{\belowdisplayskip}{3pt}
\begin{eqnarray}
F_i = \mathrm{Projector}(\mathrm{Encoder}(f_i^*)) \in \mathbb{R}^{N \times d},
\end{eqnarray}
\endgroup\noindent
where $F_i$ denotes the visual token sequence, $N$ is the number of visual tokens, and $d$ is the dimension of each token.
Only the representative frame of each scene unit is encoded, while its visual tokens and all sampled raw frames within the scene unit are retained in the device frame cache.
This avoids redundant frame encoding and reduces the computational overhead of on-device video processing.

\subsubsection{Memory Updating}
Since directly transmitting the visual tokens would incur substantial communication overhead, we compress $F_i$ before uploading:
\par\begingroup
\small
\setlength{\abovedisplayskip}{-4pt}
\setlength{\belowdisplayskip}{3pt}
\begin{eqnarray}
C_i = \mathrm{Compressor}(F_i) \in \mathbb{R}^{T \times d},
\end{eqnarray}
\endgroup\noindent
where $C_i$ denotes the compressed visual tokens for the $i$-th scene unit, and $T$ is the compression budget.
We adopt simple 2D average pooling as the compressor.
The compressed tokens are then uploaded to the cloud server and incrementally integrated into the cloud memory.
This enables continuous memory synchronization with limited communication overhead.

\begin{figure}[!t]
    \centering
    \begin{subfigure}[b]{0.485\columnwidth}
        \centering
        \includegraphics[width=\linewidth]{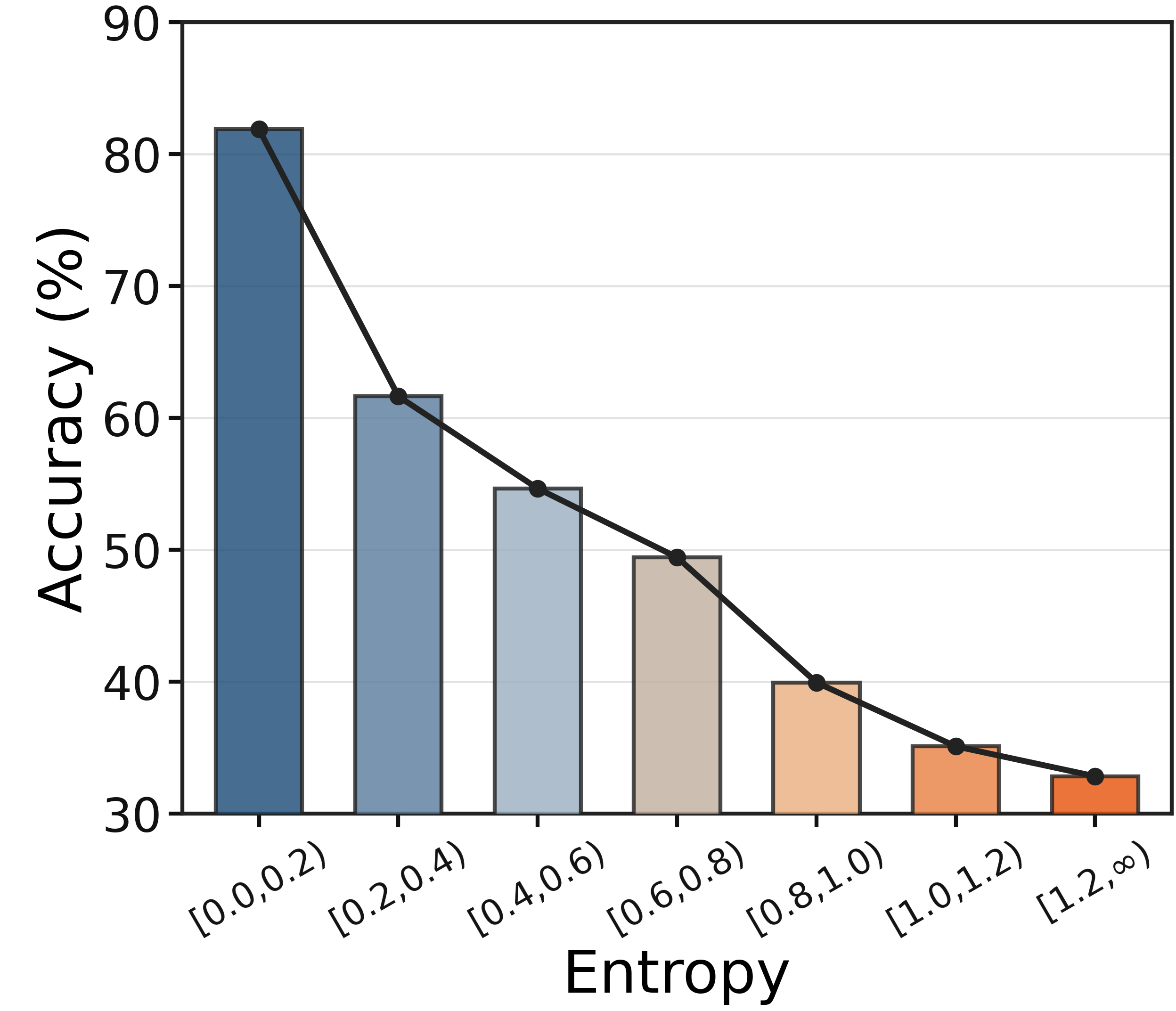}
        \caption{Accuracy}
        \label{fig:entropy_accruacy}
    \end{subfigure}
    \hfill
    \begin{subfigure}[b]{0.485\columnwidth}
        \centering
        \includegraphics[width=\linewidth]{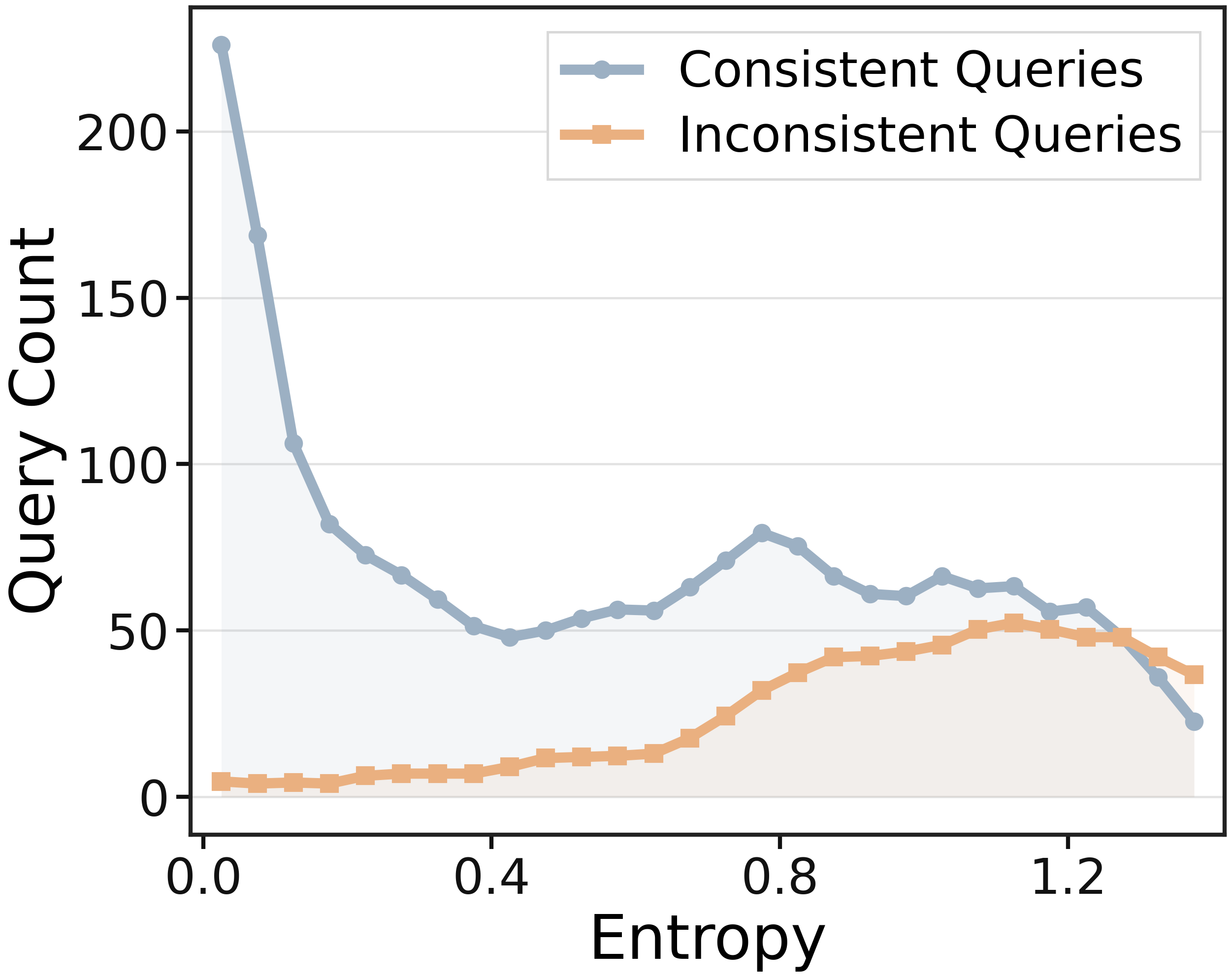}
        \caption{Query distribution}
        \label{fig:entropy_consistency}
    \end{subfigure}
    \caption{Accuracy and distributions of consistent and inconsistent queries across prediction entropy intervals.}
    \label{fig:routing}
\end{figure}

\subsection{Memory-Conditioned Entropy-Based Routing}
\label{sec:routing}
To address the first challenge discussed in Sec.~\ref{sec:introduction}, we propose a memory-conditioned entropy-based routing mechanism for \textit{Muse}.
Our key insight is that VideoLLMs tend to exhibit higher confidence in their predictions for queries they can accurately answer, as reflected by lower predictive entropy.
As shown in Fig.~\ref{fig:entropy_accruacy}, response accuracy decreases from 82\% in the lowest-entropy interval to 33\% in the highest-entropy interval, indicating a strong association between lower predictive entropy and higher response accuracy.
Based on this insight, we use the predictive entropy of the VideoLLM conditioned on the cloud memory as the routing signal to determine whether additional visual evidence is needed.

Specifically, given a query $q$ and the cloud memory $\mathcal{M}^{\mathrm{cloud}}$, we first use the VideoLLM to generate a response based on the cloud memory.
During response generation, we extract the predictive distribution $\mathbf{p}$ of the first output token over the vocabulary and compute its Shannon entropy:
\begin{equation}
H(\mathbf{p}) = -\sum\nolimits_i p_i \log p_i,
\end{equation}
where $p_i$ denotes the probability of the $i$-th vocabulary token.
This entropy measures the predictive uncertainty of the VideoLLM conditioned on the cloud memory. 
Lower entropy indicates a more concentrated predictive distribution, implying that the cloud memory may provide sufficient visual evidence for direct response generation, whereas higher entropy indicates greater uncertainty and a potential need for additional visual evidence.

To establish the relationship between predictive entropy and the need for additional visual evidence, we analyze response consistency before and after incorporating additional frames. 
Specifically, queries are categorized as \textit{consistent} if their responses remain unchanged after incorporating additional frames, and \textit{inconsistent} otherwise. 
As shown in Fig.~\ref{fig:entropy_consistency}, consistent queries exhibit a pronounced peak at low entropy values and a broader secondary peak at medium-to-high entropy values, whereas inconsistent queries are primarily concentrated in the medium-to-high entropy region. 
These distribution patterns motivate a probabilistic approach to routing decisions.

Accordingly, we employ Gaussian Mixture Models (GMMs) to characterize the entropy distributions of consistent and inconsistent queries. Given the predictive entropy $h=H(\mathbf{p})$, we estimate the posterior probability that a query belongs to the inconsistent category using Bayes' rule:
\begin{equation}
P(I\mid h)=\frac{P(I)f_I(h)}{P(I)f_I(h)+P(C)f_C(h)},
\end{equation}
where $f_I(h)$ and $f_C(h)$ denote the fitted probability density functions of inconsistent and consistent queries, respectively, and $P(I)$ and $P(C)$ are their prior probabilities estimated from the proportions of the two categories in the calibration set.
Based on this probability estimate, we adopt a fixed routing threshold $\tau$ to determine whether additional visual evidence is required.
For each query, if $P(I\mid h)<\tau$, indicating that additional visual evidence is unlikely to change the response, the VideoLLM directly returns the response generated from the cloud memory. 
Otherwise, \textit{Muse} retrieves additional fine-grained visual evidence from the mobile device and uploads the selected frames to the cloud for response generation. 
By avoiding frame transmission when additional evidence is unlikely to change the response, this strategy effectively balances response accuracy and end-to-end latency.

\subsection{Memory-Guided Online DPP-based Frame Selection}
\label{sec:selection}
To address the second challenge discussed in Sec.~\ref{sec:introduction}, we propose a memory-guided online DPP-based frame selection mechanism for \textit{Muse}.
We aim to leverage the strong reasoning capabilities of VideoLLMs to shift frame selection from query-conditioned prior inference to memory-conditioned posterior inference.
To realize this idea, we design two components: \textit{Cloud-side Posterior Cue-guided Scene Localization} and \textit{Device-side Online DPP-based Frame Selection}.
The former uses the query and the cloud memory to infer the missing visual evidence and localize scene units where the evidence is likely to appear, while the latter selects frames to cover the evidence under a limited upload budget.

\subsubsection{Cloud-side Posterior Cue-guided Scene Localization}
In this component, we introduce the cloud memory as additional context alongside the original query, enabling the VideoLLM to more accurately infer the visual evidence missing from the memory.
Formally, we leverage the reasoning capabilities of the VideoLLM to infer a set of posterior cues $\mathcal{E}$ from the query and cloud memory. 
Each cue $e_k \in \mathcal{E}$ describes a distinct visual evidence requirement for generating an accurate response.
These cues subsequently guide the localization of video segments likely to contain the missing evidence and the downstream selection of the corresponding frames.

We then transform the posterior cues into semantic guidance for localizing scene units that may contain the missing visual evidence.
Specifically, each posterior cue $e_k$ is encoded into a cue vector $\mathbf{u}_k$ by mean pooling the token embeddings obtained from the embedding layer of the VideoLLM's language model.
For each scene unit in the cloud memory, we compute the mean-pooled compressed tokens $\bar{\mathbf{C}}_i=\frac{1}{T}\sum_{t=1}^{T}C_i^{(t)}$.
The cloud then matches each cue vector $\mathbf{u}_k$ against these scene unit representations and constructs the candidate scene unit set as
\par\begingroup
\small
\setlength{\abovedisplayskip}{-4pt}
\setlength{\belowdisplayskip}{3pt}
\begin{eqnarray}
\mathcal{C}
=
\bigcup_{e_k\in\mathcal{E}}
\mathrm{TopK}_{i}
\left(
\left\langle
\frac{\mathbf{u}_k}{\|\mathbf{u}_k\|_2},
\frac{\bar{\mathbf{C}}_i}{\|\bar{\mathbf{C}}_i\|_2}
\right\rangle
\right).
\label{eq:candidate-scene-units}
\end{eqnarray}
\endgroup\noindent
Here, $\mathrm{TopK}_{i}(\cdot)$ returns the $K$ scene units most similar to each cue vector $\mathbf{u}_k$, and $\mathcal{C}$ is their union across all posterior cues.
As a result, the candidate scene-unit set $\mathcal{C}$ restricts the device-side search to scene units likely to contain the missing visual evidence.
The cloud then transmits the posterior cue vectors and the candidate scene-unit set to the device to guide online DPP-based frame selection.

\begin{figure}[t]
    \centering
    \includegraphics[width=\linewidth]{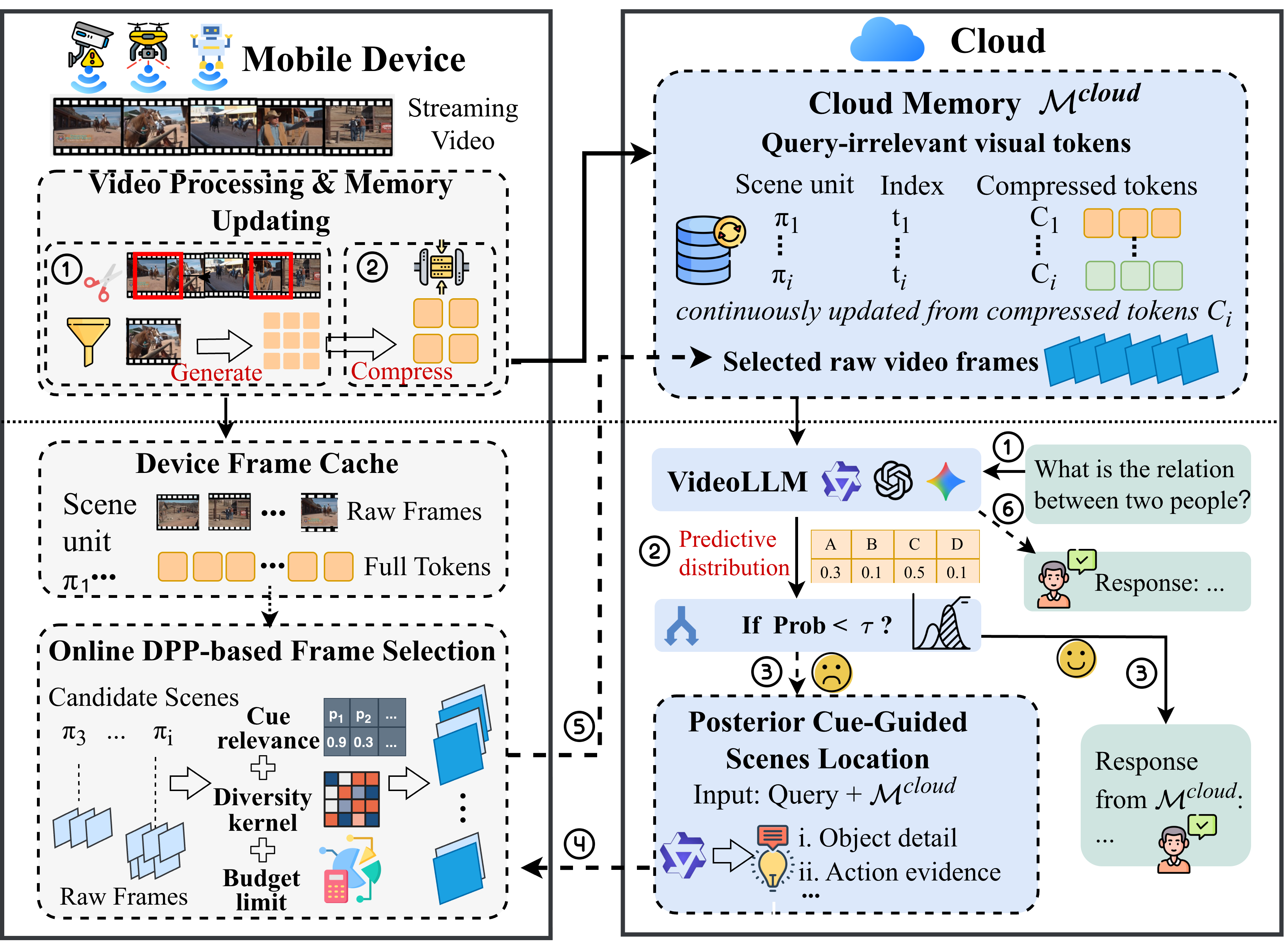}
    \caption{Overall procedure of \textit{Muse}: memory synchronization process (top) and query response process (bottom).}
    \label{fig:muse-workflow}
\end{figure}

\subsubsection{Device-side Online DPP-based Frame Selection}

Given the candidate scene-unit set received from the cloud, the mobile device selects a subset of frames, denoted by $\mathcal{U}$, for upload.
Since the constrained uplink bandwidth limits the number of frames that can be transmitted, our objective is to maximize the coverage of the candidate scene units to better capture the missing visual evidence under a limited upload budget.
To this end, we adopt the Determinantal Point Process (DPP), which provides a principled framework for jointly modeling item quality and subset diversity~\cite{greedydpp,compositionaldpp,mdp3}.
For a finite item set $\mathcal{A}=\{a_1,\ldots,a_N\}$, a DPP assigns probability to each subset $\mathcal{R}\subseteq\mathcal{A}$ using a positive semidefinite L-ensemble kernel $\mathbf{K}\in\mathbb{R}^{N\times N}$ that encodes quality and pairwise similarity:
  \par\begingroup
  \small
  \setlength{\abovedisplayskip}{-4pt}
  \setlength{\belowdisplayskip}{3pt}
  \begin{eqnarray}
  \Pr(\mathcal{R})
  =
  \frac{
  \det(\mathbf{K}_{\mathcal{R}})
  }{
  \sum_{\mathcal{R}'\subseteq\mathcal{A}}
  \det(\mathbf{K}_{\mathcal{R}'})
  },
  \label{eq:dpp-prob}
  \end{eqnarray}
  \endgroup\noindent
where $\mathbf{K}_{\mathcal{R}}$ is the principal submatrix indexed by the items in $\mathcal{R}$.
A larger determinant favors subsets containing high-quality yet mutually diverse items.
Since the denominator is independent of $\mathcal{R}$, selecting the most probable subset under an upload budget $B$ reduces to
  \par\begingroup
  \small
  \setlength{\abovedisplayskip}{-4pt}
  \setlength{\belowdisplayskip}{3pt}
  \begin{eqnarray}
  \mathcal{R}^{*}
  =
  \arg\max_{\mathcal{R}\subseteq\mathcal{A},\,|\mathcal{R}|=B}
  \det(\mathbf{K}_{\mathcal{R}}).
  \label{eq:dpp-map}
  \end{eqnarray}
  \endgroup\noindent

We instantiate this objective using DPP, where item quality reflects the relevance of each scene unit to the missing visual evidence, while diversity promotes broad coverage of the candidate scene-unit set.
However, a direct mapping from scene units to DPP items is incompatible with our frame selection setting. 
Assigning one item to each scene unit permits at most one frame to be selected from that unit, whereas a relevant scene unit may contain multiple useful frames. 
Naively duplicating an item does not resolve this conflict, because the resulting copies have identical representations. Consequently, any kernel submatrix containing multiple such copies is singular, yielding $\det(\mathbf{K}_{\mathcal{R}})=0$. 

Thus, we represent each scene unit with $M$ expanded DPP items, where $M$ specifies the maximum number of frames that can be selected from that unit. 
This representation must balance two competing requirements: items expanded from the same scene unit should retain high semantic similarity, reflecting the semantic coherence of frames within the unit, while remaining sufficiently distinct to avoid zero determinants caused by identical item representations. 
To achieve this balance, we separate the shared scene semantics from item-specific variation and introduce auxiliary frame-variation vectors with controlled pairwise similarity:
  \par\begingroup
  \small
  \setlength{\abovedisplayskip}{-4pt}
  \setlength{\belowdisplayskip}{3pt}
  \begin{eqnarray}
  \mathbf{h}_m^\top \mathbf{h}_{m'}
  =
  \begin{cases}
  1, & m = m',\\
  \rho, & m \neq m',
  \end{cases}
  \label{eq:aux-variation}
  \end{eqnarray}
  \endgroup\noindent
where $\mathbf{h}_m$ denotes the auxiliary frame-variation vector associated with the $m$-th expanded item and the parameter $\rho\in[0,1)$ controls the pairwise similarity among these vectors.

We next construct the representation of each expanded DPP item. 
For scene unit $\pi_i$, the mobile device mean-pools its retained visual tokens to obtain a compact scene feature $\bar{\mathbf{F}}_i$, which captures the shared visual semantics within the unit. 
Denoting its $m$-th expanded item by $a_{m,i}$, we construct the corresponding DPP item vector $\mathbf{z}_{m,i}$ by combining the normalized scene feature with the auxiliary frame-variation vector $\mathbf{h}_m$ through the Kronecker product:
  \par\begingroup
  \small
  \setlength{\abovedisplayskip}{-4pt}
  \setlength{\belowdisplayskip}{3pt plus 3pt minus 1pt}
  \begin{eqnarray}
  \mathbf{z}_{m,i}
  =
  \mathbf{h}_m
  \otimes
  \frac{\bar{\mathbf{F}}_i}{\|\bar{\mathbf{F}}_i\|_2}.
  \label{eq:dup-candidate}
  \end{eqnarray}
  \endgroup\noindent
The normalized scene feature preserves the shared semantics of the scene unit, while $\mathbf{h}_m$ introduces controlled variation among its expanded items. 
Specifically, for $m\neq m'$, this construction yields $\mathbf{z}_{m,i}^{\top}\mathbf{z}_{m',i}=\rho$. 
The items therefore remain semantically related but distinguishable, allowing multiple frames to be selected from the same relevant scene unit, as theoretically analyzed in Appendix~\ref{app:dpp_analysis}.

\begin{algorithm}[t]
\caption{Online DPP-based Frame Selection}
\label{alg:edge-dpp}
\KwIn{
device-side scene features $\{\bar{\mathbf{F}}_i\}$;
query vector $\mathbf{u}^{q}$;
posterior cue vectors $\{\mathbf{u}_k\}$;
candidate scene-unit set $\mathcal{C}$;
upload budget $B$.
}
\KwOut{
Uploaded frame set $\mathcal{U}$.
}

Initialize $\mathcal{U}\leftarrow\emptyset$, $\mathcal{W}\leftarrow\emptyset$\;

Compute $\{r_i\}$ by Eq.~\eqref{eq:warmup-relevance}\;

\While{$\{\mathbf{u}_k\}$ and $\mathcal{C}$ are unavailable \textbf{and} $|\mathcal{U}|<B$}{
$i^*\leftarrow \arg\max_{i:\pi_i\notin\mathcal{W}} r_i$\;
Select and upload one raw frame $f$ from $\pi_{i^*}$\;
$\mathcal{U}\leftarrow\mathcal{U}\cup\{f\}$, $\mathcal{W}\leftarrow\mathcal{W}\cup\{\pi_{i^*}\}$\;
}

\If{$|\mathcal{U}|=B$}{
\Return $\mathcal{U}$\;
}

Construct the expanded item set $\widetilde{\mathcal{A}}$ from $\mathcal{C}\cup\mathcal{W}$ using Eqs.~\eqref{eq:aux-variation}$\sim$\eqref{eq:dup-candidate}\;

Construct the cue-guided DPP kernel $\mathbf{K}$ using Eq.~\eqref{eq:dup-candidate} and Eqs.~\eqref{eq:cue-quality}$\sim$\eqref{eq:dpp-kernel}\;

Initialize the selected set $\mathcal{R}\leftarrow\{a_{1,i}\in\widetilde{\mathcal{A}}\mid \pi_i\in\mathcal{W}\}$\;

\While{$|\mathcal{U}|<B$}{
Select $a^*$ according to Eq.~\eqref{eq:dpp-greedy}\;
Select and upload one raw frame $f$ from $\pi_{i(a^*)}$\;
$\mathcal{R}\leftarrow\mathcal{R}\cup\{a^*\}$, $\mathcal{U}\leftarrow\mathcal{U}\cup\{f\}$\;
}

\Return $\mathcal{U}$\;
\end{algorithm}

We now describe the detailed frame selection procedure.
Because posterior cues are generated on the cloud server and are not immediately available, we perform query-guided warm-up uploads on the mobile device in parallel with cloud-side cue generation. 
During warm-up, the device encodes the original query into a query vector $\mathbf{u}^q$ and computes the query relevance score $r_i$ of each available scene unit $\pi_i$:
 \par\begingroup
 \small
 \setlength{\abovedisplayskip}{-4pt}
 \setlength{\belowdisplayskip}{3pt plus 3pt minus 1pt}
 \begin{eqnarray}
 r_i
 =
 \left\langle
 \frac{\bar{\mathbf{F}}_i}{\|\bar{\mathbf{F}}_i\|_2},
 \frac{\mathbf{u}^q}{\|\mathbf{u}^q\|_2}
 \right\rangle.
 \label{eq:warmup-relevance}
 \end{eqnarray}
 \endgroup\noindent
The device processes scene units in descending order of $r_i$, randomly selecting and uploading one raw frame from each scene unit until the posterior cue vectors arrive or the upload budget $B$ is reached.
Let $\mathcal{W}$ denote the set of scene units from which one frame has been uploaded during warm-up, which is subsequently incorporated into the expanded item set and used to initialize the selected set for greedy DPP inference.

Once the posterior cue vectors and the candidate scene-unit set $\mathcal{C}$ arrive, the device switches to cue-guided DPP-based frame selection.
It expands each scene unit in $\mathcal{C}\cup\mathcal{W}$ into $M$ DPP items, forming the item set $\widetilde{\mathcal{A}}=\{a_{m,i}\mid\pi_i\in\mathcal{C}\cup\mathcal{W},\,m=1,\ldots,M\}$.
For each item $a\in\widetilde{\mathcal{A}}$, we write $a=a_{m,i}$, in which $i$ indexes its associated scene unit $\pi_{i}$ (\textit{i.e.}, $a \in \pi_i$) and $m$ denotes its expansion index within unit $\pi_i$.
The device computes its cue-guided quality $q_a$ by matching the corresponding scene feature against the posterior cue vectors:
 \par\begingroup
 \small
 \setlength{\abovedisplayskip}{-4pt}
 \setlength{\belowdisplayskip}{3pt plus 3pt minus 1pt}
 \begin{eqnarray}
 q_a
 =
 \mathrm{ReLU}
 \left(
 \max_k
 \left\langle
 \frac{\bar{\mathbf{F}}_{i(a)}}{\|\bar{\mathbf{F}}_{i(a)}\|_2},
 \frac{\mathbf{u}_k}{\|\mathbf{u}_k\|_2}
 \right\rangle
 \right).
 \label{eq:cue-quality}
 \end{eqnarray}
 \endgroup\noindent
The resulting $q_a$ serves as the quality score of item $a$ in the subsequent DPP kernel.
Since $q_a$ depends only on $\pi_{i(a)}$, all $M$ items in the same scene unit share the same quality score.

The device then constructs the cue-guided DPP kernel from the item vectors and quality scores. Its similarity matrix is
 \par\begingroup
\small
\setlength{\abovedisplayskip}{-4pt}
 \setlength{\belowdisplayskip}{3pt plus 3pt minus 1pt}
 \begin{eqnarray}
 S_{a,a'}
 =
 \left\langle \mathbf{z}_a,\mathbf{z}_{a'} \right\rangle,
 \qquad
 a,a'\in\widetilde{\mathcal{A}},
 \label{eq:dpp-similarity}
 \end{eqnarray}
 \endgroup\noindent
where $\mathbf{z}_a$ denotes the item vector of item $a$, given by Eq.~\eqref{eq:dup-candidate} as $\mathbf{z}_a=\mathbf{z}_{m(a),i(a)}$, and $\mathbf{S}$ captures the pairwise semantic redundancy between items. Let $\mathbf{q}=[q_a]_{a\in\widetilde{\mathcal{A}}}$ denote the cue-guided quality vector. The DPP kernel is
  \par\begingroup
  \small
  \setlength{\abovedisplayskip}{-4pt}
  \setlength{\belowdisplayskip}{3pt plus 3pt minus 1pt}
  \begin{eqnarray}
  \mathbf{K}
  =
  \mathrm{diag}(\mathbf{q})\,
  \mathbf{S}\,
  \mathrm{diag}(\mathbf{q}).
  \label{eq:dpp-kernel}
  \end{eqnarray}
  \endgroup\noindent
This construction integrates cue relevance with the pairwise redundancy structure for diversity-aware selection.
Using the DPP kernel $\mathbf{K}$, \textit{Muse} performs greedy maximum a posteriori (MAP) inference~\cite{greedydpp} over $\widetilde{\mathcal{A}}$.
Let $\mathcal{R}\subseteq\widetilde{\mathcal{A}}$ denote the set of items selected so far during the greedy inference.
Since each scene unit in $\mathcal{W}$ has contributed exactly one frame during warm-up, we represent this frame by the first expanded item $a_{1,i}$ and initialize $\mathcal{R}=\{a_{1,i}\in\widetilde{\mathcal{A}}\mid\pi_i\in\mathcal{W}\}$.
At each step, we select the item with the maximum marginal gain:
 \par\begingroup
 \small
 \setlength{\abovedisplayskip}{-4pt}
 \setlength{\belowdisplayskip}{3pt}
 \begin{eqnarray}
 a^*
 =
 \arg\max_{a\in\widetilde{\mathcal{A}}\setminus\mathcal{R}}
 \frac{
 \det\!\left(\mathbf{K}_{\mathcal{R}\cup\{a\}}\right)
 }{
\det\!\left(\mathbf{K}_{\mathcal{R}}\right)
 }.
 \label{eq:dpp-greedy}
 \end{eqnarray}
 \endgroup\noindent
The device then randomly samples and uploads an unuploaded raw frame from the scene unit $\pi_{i(a^*)}$, updates $\mathcal{R}\leftarrow\mathcal{R}\cup\{a^*\}$, and repeats until the upload budget $B$ is reached.

Based on the above design, the online selection process is summarized in Algorithm~\ref{alg:edge-dpp}: Lines~1$\sim$2 initialize $\mathcal{U}$, $\mathcal{W}$ and compute warm-up relevance; Lines~3$\sim$8 perform warm-up uploading; Lines~9$\sim$11 construct expanded items and the cue-guided DPP kernel, and initialize $\mathcal{R}$; Lines~12$\sim$16 iteratively select items using MAP and upload their corresponding frames until the upload budget is reached, after which $\mathcal{U}$ is returned.

\subsection{Overall Procedure}
This subsection details the overall procedure of \textit{Muse}.
As illustrated in Fig.~\ref{fig:muse-workflow}, the procedure consists of the memory synchronization process, which runs continuously with the incoming video stream, and the query response process, which is triggered by a user query.
In the memory synchronization process, \textit{Muse} continuously processes the incoming video stream on the mobile device.
First, it groups incoming frames into scene units, filters a representative frame from each unit, and encodes and compresses the resulting visual tokens.
Meanwhile, the original visual tokens and all sampled raw frames are retained in the device frame cache.
Second, the compressed tokens are uploaded to the cloud for incremental memory synchronization.
In the query response process, the VideoLLM first generates a predictive distribution conditioned on the user query and the cloud memory.
Next, the router uses the GMMs to estimate the probability of response inconsistency based on the entropy of the predictive distribution.
If this probability is below $\tau$, the VideoLLM directly generates a response from the cloud memory. 
Otherwise, the VideoLLM generates posterior cues from the query and cloud memory to localize candidate scene units. 
These candidates are sent to the mobile device to guide online DPP-based frame selection under a limited upload budget. 
Finally, the selected frames are uploaded to the cloud, where they are integrated into the cloud memory for response generation.

\section{Experiment}

\subsection{Experimental Setup}
\subsubsection{Hardware, Models, and Datasets}
We emulate a device-cloud environment based on an NVIDIA Jetson TX2 NX as the device and a server equipped with NVIDIA A40 GPUs.
We limit the uplink bandwidth from the device to the cloud to 8 Mbps, which falls within the reported range of mobile network uplink speeds~\cite{tmobile_broadband,verizon_network_performance}, to evaluate system performance under bandwidth-constrained conditions.
We evaluate \textit{Muse} using two representative open-source VideoLLMs: Qwen2-VL-7B-Instruct~\cite{qwen2vl} and VideoLLaMA3-7B~\cite{videollama3}.
Experiments are conducted on three widely used benchmarks: StreamingBench~\cite{streamingbench}, LongVideoBench~\cite{wu2024longvideobench}, and Video-MME~\cite{fu2025video}.
StreamingBench focuses on streaming video understanding, while LongVideoBench and Video-MME cover videos of varying durations, from short clips to approximately one hour.
Detailed dataset statistics are provided in Appendix~\ref{app:datasets}.

\begin{table*}[t]
\centering
\caption{Accuracy (\%) and end-to-end latency (s) on the Real-Time Visual Understanding tasks of StreamingBench.}
\label{tab:streamingbench_results}
\footnotesize
\setlength{\tabcolsep}{1.8pt}
\renewcommand{\arraystretch}{1.08}
\resizebox{\textwidth}{!}{%
\begin{tabular}{@{}llcccccccccccccccccccccc@{}}
\toprule
\multirow{2}{*}{Model} & \multirow{2}{*}{Method}
 & \multicolumn{2}{c}{OP} & \multicolumn{2}{c}{CR} & \multicolumn{2}{c}{CS} & \multicolumn{2}{c}{ATP} & \multicolumn{2}{c}{EU} & \multicolumn{2}{c}{TR} & \multicolumn{2}{c}{PR} & \multicolumn{2}{c}{SU} & \multicolumn{2}{c}{ACP} & \multicolumn{2}{c}{CT} & \multicolumn{2}{c}{All} \\
\cmidrule(lr){3-4} \cmidrule(lr){5-6} \cmidrule(lr){7-8} \cmidrule(lr){9-10} \cmidrule(lr){11-12} \cmidrule(lr){13-14} \cmidrule(lr){15-16} \cmidrule(lr){17-18} \cmidrule(lr){19-20} \cmidrule(lr){21-22} \cmidrule(lr){23-24}
 & & Acc. & Lat. & Acc. & Lat. & Acc. & Lat. & Acc. & Lat. & Acc. & Lat. & Acc. & Lat. & Acc. & Lat. & Acc. & Lat. & Acc. & Lat. & Acc. & Lat. & Acc. & Lat. \\
\midrule
\multirow{5}{*}{\shortstack[l]{Qwen2-VL-7B\\Instruct}}
& Cloud
& \underline{77.24} & 1668.87
& \underline{81.25} & 1054.52
& \textbf{75.71} & 1707.18
& \textbf{78.14} & 1704.54
& \textbf{73.42} & 1802.51
& \underline{71.34} & 1694.92
& 68.52 & 809.39
& 59.76 & 2211.60
& \underline{65.06} & 1525.18
& \textbf{42.02} & 1246.95
& \underline{69.90} & 1622.78 \\

& Venus
& 74.98 & 19.78
& \textbf{81.77} & 11.77
& \underline{75.08} & 19.77
& 74.17 & 20.47
& \underline{71.10} & 18.93
& 69.16 & 18.38
& \underline{70.68} & 12.42
& \underline{60.30} & 21.84
& 61.65 & 17.49
& 39.89 & 17.53
& 68.09 & 18.61 \\

& Venus+
& 74.80 & 21.63
& \textbf{81.77} & 13.87
& \underline{75.08} & 22.10
& 74.81 & 22.30
& \underline{71.10} & 20.57
& 68.54 & 20.23
& 70.06 & 14.20
& 60.03 & 23.78
& 62.12 & 19.18
& \underline{40.60} & 19.28
& 68.13 & 20.50 \\

& Vanilla
& 72.90 & \underline{15.42}
& 75.78 & \underline{11.49}
& 73.82 & \underline{16.92}
& 72.35 & \underline{15.50}
& 70.25 & \underline{16.31}
& 68.22 & \underline{14.59}
& \textbf{75.93} & \underline{11.21}
& 56.50 & \underline{16.65}
& 60.80 & \underline{13.23}
& 40.43 & \underline{15.49}
& 66.69 & \underline{15.01} \\

& \textit{Muse}
& \textbf{78.05} & \textbf{10.28}
& 78.12 & \textbf{4.87}
& 74.76 & \textbf{8.73}
& \underline{75.88} & \textbf{11.35}
& 70.25 & \textbf{9.31}
& \textbf{72.59} & \textbf{13.35}
& \textbf{75.93} & \textbf{6.76}
& \textbf{62.60} & \textbf{13.42}
& \textbf{67.05} & \textbf{11.17}
& 39.36 & \textbf{12.14}
& \textbf{70.10} & \textbf{10.69} \\

\midrule
\multirow{5}{*}{\shortstack[l]{VideoLLaMA3\\7B}}
& Cloud
& \textbf{78.32} & 1668.62
& \underline{76.56} & 1054.26
& 79.18 & 1706.91
& \textbf{81.35} & 1704.28
& 72.78 & 1802.26
& \textbf{76.64} & 1694.66
& 64.81 & 809.13
& \textbf{67.48} & 2211.35
& 66.19 & 1524.94
& 46.81 & 1246.70
& \underline{72.42} & 1622.52 \\

& Venus
& 75.79 & 18.87
& \underline{76.56} & 10.97
& \underline{79.71} & 19.05
& 79.10 & 19.65
& 72.15 & 18.06
& 71.65 & 17.56
& 74.07 & 11.66
& 65.31 & 21.03
& 67.99 & 16.60
& 50.18 & 16.79
& 71.84 & 17.79 \\

& Venus+
& 75.52 & 19.99
& 75.78 & 11.95
& 79.28 & 20.27
& \underline{79.21} & 20.72
& \underline{73.00} & 19.19
& 70.61 & 18.75
& \underline{75.31} & 12.55
& \underline{65.85} & 22.23
& 67.99 & 17.74
& 51.06 & 18.10
& 71.82 & 18.93 \\

& Vanilla
& \underline{77.78} & \underline{9.53}
& \textbf{81.25} & \underline{8.47}
& 79.50 & \underline{15.42}
& 72.99 & \textbf{7.59}
& 72.15 & \underline{11.23}
& 64.80 & \textbf{8.11}
& \textbf{81.48} & \underline{9.93}
& 61.79 & \textbf{10.58}
& \underline{68.47} & \underline{11.27}
& \underline{55.32} & \textbf{12.09}
& 71.14 & \underline{10.47} \\

& \textit{Muse}
& \textbf{78.32} & \textbf{8.38}
& \textbf{81.25} & \textbf{4.83}
& \textbf{80.13} & \textbf{7.18}
& 77.81 & \underline{8.97}
& \textbf{77.85} & \textbf{8.88}
& \underline{72.27} & \underline{12.44}
& \textbf{81.48} & \textbf{5.65}
& 64.63 & \underline{13.71}
& \textbf{69.60} & \textbf{9.32}
& \textbf{60.11} & \underline{13.19}
& \textbf{74.02} & \textbf{9.57} \\

\bottomrule
\end{tabular}%
}
\end{table*}

\begin{table*}[t]
\centering
\caption{Accuracy and end-to-end latency on the Video-MME and LongVideoBench.}
\label{tab:deployment_results}
\footnotesize
\setlength{\tabcolsep}{4.41pt}
\renewcommand{\arraystretch}{1}
\resizebox{\textwidth}{!}{%
\begin{tabular}{@{}llcccccccc@{}}
\toprule
\multirow{2}{*}{Model} & \multirow{2}{*}{Method}
& \multicolumn{2}{c}{Video-MME (Short)}
& \multicolumn{2}{c}{Video-MME (Medium)}
& \multicolumn{2}{c}{Video-MME (Long)}
& \multicolumn{2}{c}{LongVideoBench (val)} \\

\cmidrule(lr){3-4}
\cmidrule(lr){5-6}
\cmidrule(lr){7-8}
\cmidrule(lr){9-10}

& & Accuracy(\%) & Latency
& Accuracy(\%) & Latency
& Accuracy(\%) & Latency
& Accuracy(\%) & Latency \\
\midrule

\multirow{5}{*}{Qwen2-VL-7B-Instruct}
& Cloud
& \underline{68.6} & 298.2s
& 56.7 & 32.8min
& 48.2 & 152.4min
& \textbf{55.9} & 51.0min \\

& Venus
& 66.7 & 12.0s
& 52.7 & 12.9s
& 48.4 & 13.5s
& 52.1 & 14.9s \\

& Venus+
& 66.4 & 13.6s 
& 53.1 & 14.6s
& 48.6 & 15.2s 
& 53.6 & 16.2s \\

& Vanilla
& 67.9 & \underline{10.7s}
& \underline{57.4} & \underline{10.6s}
& \underline{51.4} & \underline{12.3s}
& 52.1 & \underline{12.4s} \\

& \textit{Muse}
& \textbf{70.7} & \textbf{8.3s}
& \textbf{58.9} & \textbf{9.1s}
& \textbf{52.1} & \textbf{8.8s}
& \underline{55.1} & \textbf{9.5s} \\
\midrule

\multirow{5}{*}{VideoLLaMA3-7B}
& Cloud
& \underline{71.8} & 296.9s
& \underline{58.4} & 32.7min
& 51.3 & 152.4min
& \textbf{58.7} & 50.9min \\

& Venus
& 70.0 & 11.1s
& 56.4 & 12.1s
& 51.4 & 12.6s
& 55.5 & 13.6s \\

& Venus+
& 70.0 & 12.3s
& 56.4 & 13.4s 
& 53.0 & 14.0s 
& 55.9 & 14.6s \\

& Vanilla
& 71.2 & \underline{8.2s}
& 58.0 & \underline{10.2s}
& \underline{54.4} & \underline{11.3s}
& 54.1 & \textbf{8.0s} \\

& \textit{Muse}
& \textbf{72.7} & \textbf{6.2s}
& \textbf{58.8} & \textbf{7.5s}
& \textbf{55.6} & \textbf{8.3s}
& \underline{58.0} & \underline{9.6s} \\

\bottomrule
\end{tabular}%
}
\end{table*}

\subsubsection{Baseline Methods}
We compare \textit{Muse} with four VideoLLM-powered baselines including centralized deployment methods on cloud servers and edge-cloud collaborative methods in terms of accuracy and end-to-end response latency.
The first baseline, denoted by \textit{Cloud}, adopts centralized deployment to quantify the system cost of cloud-based video understanding.
The second baseline is the state-of-the-art edge-cloud collaborative system \textit{Venus}~\cite{venus}, which we include to evaluate the effectiveness of \textit{Muse} on mobile devices.
The third baseline, denoted by \textit{Venus+}, is an enhanced variant of \textit{Venus} that incorporates posterior evidence inference for frame selection.
The fourth baseline, denoted by \textit{Vanilla}, is a basic implementation of the memory-based device-cloud collaborative architecture illustrated in Fig.~\ref{fig:overview}, without the proposed routing and frame selection optimizations. We include it to evaluate the effectiveness of these two mechanisms.

\begin{enumerate}[label=(\arabic*), leftmargin=*]
    \item \textit{Cloud} uploads the raw video generated by the mobile device to the cloud server without local inference. An existing centralized deployment system~\cite{aks} processes the uploaded raw video and generates the response when a query arrives.
    
    \item \textit{Venus}~\cite{venus} continuously processes the raw video stream on the device to construct a device semantic memory.
    When a query arrives, the device memory is used to retrieve and select query-relevant frames.
    The selected frames are then transmitted to the server for final response generation.
    
    \item \textit{Venus+} improves the frame selection component of \textit{Venus}~\cite{venus} by using the VideoLLM to first infer the visual evidence required by the query.
    The inferred evidence then guides frame selection from the device memory.

    \item \textit{Vanilla} follows the architecture in Fig.~\ref{fig:overview} with the same cloud memory. It prompts the VideoLLM to assess memory sufficiency and, when necessary, retrieves the top-$K$ frames from the device cache based on their semantic similarity to the original query.
\end{enumerate}

\subsubsection{Implementation Details}
All input videos are uniformly sampled at 8 FPS, following a common setting in existing edge-cloud collaborative methods. 
On StreamingBench, queries arrive during video streaming, whereas on Video-MME and LongVideoBench, we follow the evaluation setting adopted in prior work~\cite{venus}.%
For routing, we fit two GMMs for each VideoLLM backbone to model the entropy distributions of consistent and inconsistent queries, respectively.
The GMMs used for StreamingBench and LongVideoBench are fitted on Video-MME (Short), whereas those used for Video-MME are fitted on the LongVideoBench (val).
The routing threshold is set to $\tau=0.15$.
The frame selection budget is fixed at 16 frames.
End-to-end latency is measured from query arrival until the system completes response generation. 
Each experiment is repeated three times, and the average results are reported. 
Additional implementation details are provided in Appendix~\ref{app:implementation}.

\subsection{Main Results}

Tables~\ref{tab:streamingbench_results} and~\ref{tab:deployment_results} report the accuracy and end-to-end latency of different methods across benchmarks and VideoLLM backbones.
In terms of accuracy, \textit{Muse} consistently outperforms \textit{Venus} and \textit{Venus+} across all evaluated benchmarks and VideoLLM backbones in overall accuracy. On StreamingBench, \textit{Muse} achieves overall accuracies of 70.10\% and 74.02\% with Qwen2-VL and VideoLLaMA3, respectively, outperforming \textit{Venus} by 2.01\% and 2.18\%.
Compared with \textit{Cloud}, \textit{Muse} achieves higher accuracy with both backbones, improving accuracy by 0.20\% and 1.60\%, respectively.
Compared with \textit{Vanilla}, \textit{Muse} further improves overall accuracy by 2.88\%--3.41\%. 
On Video-MME, \textit{Muse} achieves the highest accuracy across all video duration settings with both VideoLLM backbones, with the largest improvement of 6.2\% over \textit{Venus} on Video-MME (Medium) with Qwen2-VL. 
On LongVideoBench, \textit{Muse} maintains competitive accuracy against \textit{Cloud}, with gaps of only 0.8\% and 0.7\% for Qwen2-VL and VideoLLaMA3, respectively, while outperforming the remaining baselines. Overall, \textit{Muse} improves accuracy over \textit{Venus} by 2.01\%--6.20\% across the evaluated benchmarks and VideoLLM backbones. 
These results demonstrate the effectiveness of our cloud memory design, particularly the memory-conditioned entropy-based routing and memory-guided online DPP-based frame selection.

In terms of end-to-end latency, \textit{Muse} consistently outperforms \textit{Venus} and \textit{Venus+} across all evaluated benchmarks and VideoLLM backbones.
On StreamingBench, \textit{Muse} reduces the overall latency from 18.61s to 10.69s with Qwen2-VL and from 17.79s to 9.57s with VideoLLaMA3, achieving 1.74$\times$ and 1.86$\times$ speedups over \textit{Venus}, respectively.
Compared with \textit{Vanilla}, \textit{Muse} further reduces the overall latency by 28.8\% and 8.6\% while improving accuracy with the two backbones. 
Although \textit{Vanilla} also reduces latency compared with \textit{Venus}, it incurs accuracy degradation, whereas \textit{Muse} achieves both lower latency and higher accuracy.
Similar efficiency advantages are observed on Video-MME and LongVideoBench. For Qwen2-VL on Video-MME (Short), \textit{Muse} responds in only 8.3s, compared with 298.2s for \textit{Cloud}, 12.0s for \textit{Venus}, 13.6s for \textit{Venus+}, and 10.7s for \textit{Vanilla}. 
This advantage extends to longer videos, with \textit{Muse} achieving latencies of 9.1s and 8.8s on Video-MME (Medium) and Video-MME (Long), respectively, and 9.5s on LongVideoBench. 
With VideoLLaMA3, \textit{Muse} maintains low latency ranging from 6.2s to 9.6s across these benchmarks. 
Although \textit{Vanilla} achieves slightly lower latency on LongVideoBench with VideoLLaMA3, \textit{Muse} improves accuracy by 3.9\%. 
Overall, \textit{Muse} delivers 1.42$\times$--1.86$\times$ speedups in end-to-end latency over \textit{Venus} across the evaluated benchmarks. 
Together, these results demonstrate that \textit{Muse} substantially reduces response latency while maintaining competitive accuracy across diverse online video understanding tasks.

\begin{figure}[t]
    \includegraphics[width=\linewidth]{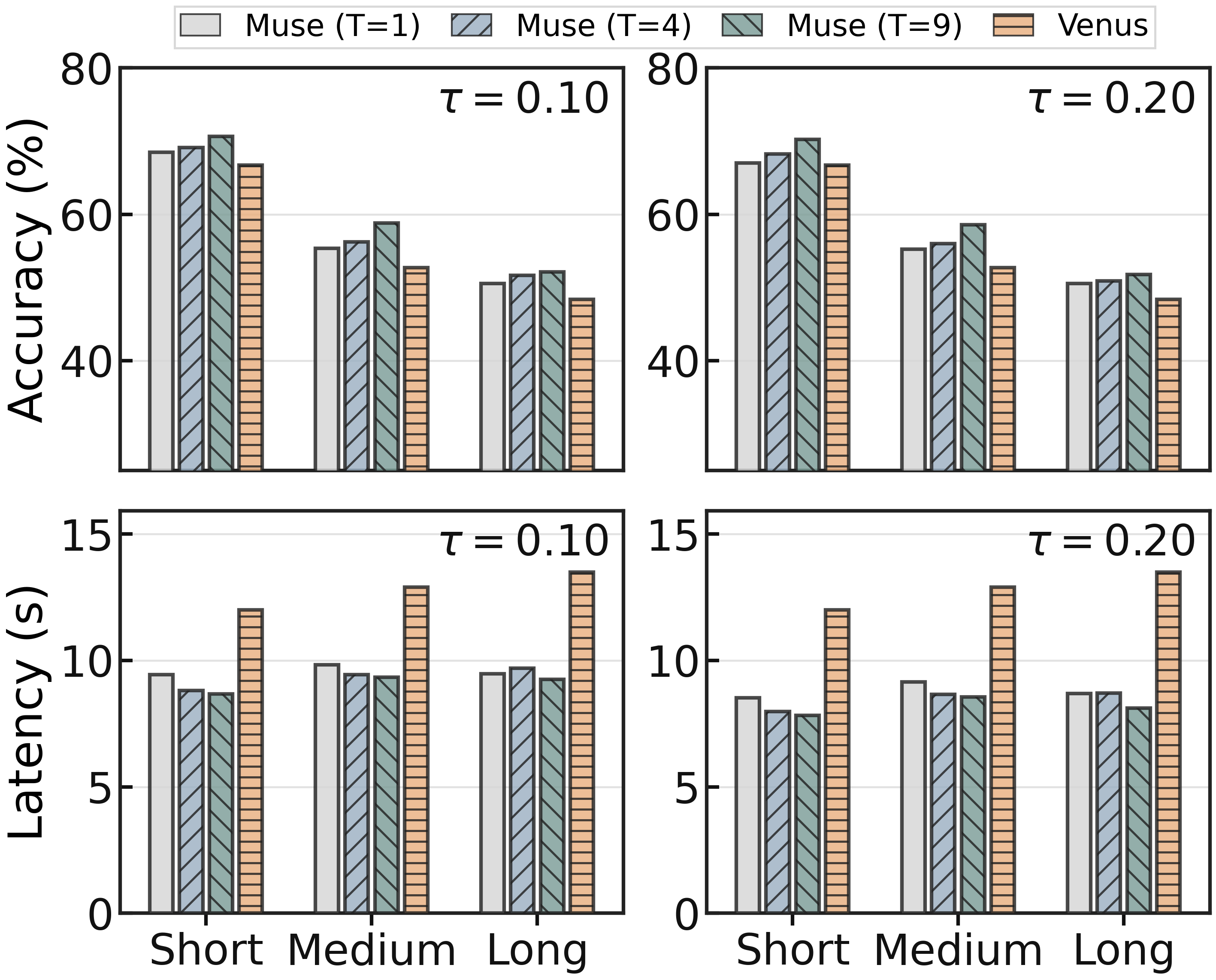}
    \vspace{-0.25in}
    \caption{Effectiveness and robustness analysis of the cloud-memory design on Video-MME using Qwen2-VL under different compression budgets and routing thresholds.}
    \label{fig:memory_granularity_ablation}
    \vspace{-8pt}
\end{figure}

\subsection{Ablation Study}
\subsubsection{Robustness of Cloud Memory Design}
We evaluate the robustness of the cloud memory design by varying the compression budget $T$.
This section examines whether \textit{Muse} remains effective when the cloud memory becomes more compact or more detailed.
As shown in Fig.~\ref{fig:memory_granularity_ablation}, \textit{Muse} maintains stable accuracy across $T \in \{1, 4, 9\}$.
Importantly, all three budget settings achieve much lower latency than \textit{Venus}, showing that a coarser memory granularity does not compromise the latency advantage of \textit{Muse}. 
Additional analysis of the computational and communication overhead of the memory synchronization is provided in Appendix~\ref{app:memory_overhead}.

\subsubsection{Effectiveness and Robustness of Memory-Conditioned Entropy-Based Routing}

\begin{figure}[t]
    \centering
    \includegraphics[width=\linewidth]{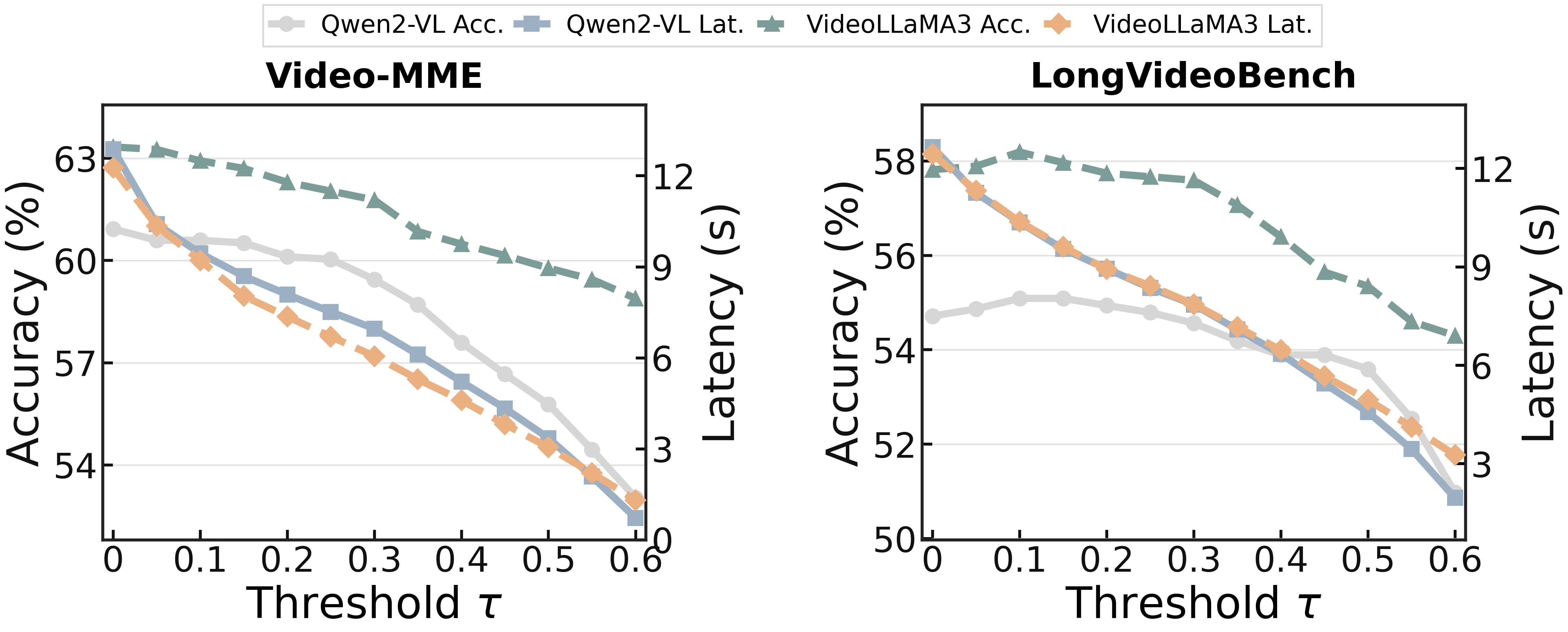}
    \vspace{-0.25in}
    \caption{Effectiveness and robustness analysis of the memory-conditioned entropy-based routing mechanism.}
    \label{fig:qwen_videomme_threshold_ablation}
    \vspace{-8pt}
\end{figure}

We evaluate the effectiveness and robustness of memory-conditioned entropy-based routing by examining the impact of the threshold $\tau$ on response accuracy and end-to-end latency, as shown in Fig.~\ref{fig:qwen_videomme_threshold_ablation}.
At $\tau=0$, all queries trigger additional frame retrieval, resulting in high response accuracy but also the highest latency.
As $\tau$ increases, more queries are served directly from the cloud memory, substantially reducing latency while maintaining relatively stable accuracy within a moderate range.
However, excessively large thresholds lead to noticeable accuracy degradation, as more queries requiring additional visual evidence are incorrectly routed to memory-based response generation.
These results demonstrate the effectiveness of memory-conditioned entropy-based routing. 
Moreover, the routing threshold $\tau$ can be adjusted to accommodate different application requirements.
We further analyze the fraction of queries bypassing additional frame transmission across different StreamingBench tasks in Appendix~\ref{app:transmission_avoidance}.

\subsubsection{Effectiveness of Memory-Guided Online DPP-based Frame Selection}

To evaluate memory-guided online DPP-based frame selection, we conduct a cumulative ablation study on Video-MME using Qwen2-VL under $T=1$, progressively incorporating posterior cue-guided scene localization and online DPP-based frame selection into a baseline that adopts the frame-selection method of \textit{Venus}~\cite{venus}.
As shown in Table~\ref{tab:qwen-videomme-dpp-ablation}, posterior cue-guided scene localization improves overall accuracy from 57.0\% to 59.3\%, demonstrating the benefit of using cloud memory to infer missing visual evidence and localize relevant scenes.
Incorporating online DPP-based frame selection further increases the overall accuracy to 59.7\%. 
The computational overhead of DPP-based frame selection is further analyzed in Appendix~\ref{app:dpp_latency}.
Overall, the incremental improvements demonstrate the effectiveness of memory-guided online DPP-based frame selection.

\begin{table}[t]
    \centering
    \footnotesize
    \setlength{\tabcolsep}{4pt}
    \renewcommand{\arraystretch}{1.08}
    \caption{Ablation of Memory-Guided Online DPP-based Frame Selection on Video-MME.}
    \label{tab:qwen-videomme-dpp-ablation}
    \begin{tabular}{@{}p{0.53\columnwidth}cccc@{}}
    \toprule
    Method & Short & Medium & Long & Overall \\
    \midrule
    \textit{Baseline}
    & 66.8 & 54.1 & 50.1 & 57.0 \\

    \textbf{\textit{+ Posterior Scene Localization}}
    & \textbf{70.6} & 56.2 & 51.2 & 59.3 \\

    \textbf{\textit{+ Posterior Scene Localization}}
    & \multirow{2}{*}{70.0}
    & \multirow{2}{*}{\textbf{57.0}}
    & \multirow{2}{*}{\textbf{52.2}}
    & \multirow{2}{*}{\textbf{59.7}} \\

    \quad \& \textbf{\textit{DPP-based Frame Selection}}
    & & & & \\
    \bottomrule
    \end{tabular}
    \vspace{-8pt}
  \end{table}

\section{Related Work}
\subsection{Video Understanding with VideoLLMs}

Video Large Language Models (VideoLLMs) enable video understanding through natural-language interaction by integrating visual representations with large language models~\cite{qwen25,qwen3vl,llavavideo}.
However, the large number of visual tokens generated from video frames incurs substantial computational overhead~\cite{prunevid,llavamini}.
To improve inference efficiency, existing methods primarily focus on two approaches: frame selection~\cite{aks,mdp3,bolt} and token pruning or compression~\cite{fastvid,tome}.
For example, AKS~\cite{aks} adaptively selects frames by jointly optimizing query relevance and video coverage, while FastVID~\cite{fastvid} employs density-based pruning to remove redundant visual tokens while preserving temporal structure.

\subsection{Video Processing on Edge Devices}
Efficient video processing on resource-constrained edge devices has been widely studied for applications such as camera networks, autonomous driving, and smart-city systems~\cite{focus,drivelm,gong2025cetc}.
Edge-based video processing includes frame filtering~\cite{crucio,reducto,edgeassist}, region-of-interest extraction~\cite{crossroi}, and feature encoding~\cite{resmap,taskcom,biswift} to reduce the computation and communication required for downstream analytics.
Recent advances in vision-language models have enabled the deployment of lightweight vision-language models on edge devices~\cite{mobileclip,smolvlm}.
For example, MobileCLIP~\cite{mobileclip} introduces a lightweight vision encoder suitable for edge devices.
Building on this capability, edge-cloud collaborative systems
combine device-side visual processing with cloud-based LLM
inference to support different tasks~\cite{qian2025edgevlm,holotrace,wang2026task}.
For example, HoloTrace~\cite{holotrace} employs a CLIP encoder on the edge device for video anomaly detection.

\section{Conclusion}
In this paper, we propose \textit{Muse}, a memory-based device-cloud collaborative system for efficient online video understanding. \textit{Muse} continuously constructs a cloud memory of query-irrelevant visual tokens, directly generating responses based on the memory whenever possible and uploading the selected frames only when necessary.
Our extensive evaluation shows that \textit{Muse} achieves a 1.42$\times$$\sim$1.86$\times$ speedup in end-to-end latency and a 2.01\%$\sim$6.20\% improvement in accuracy compared to the state-of-the-art baselines.

\bibliographystyle{ACM-Reference-Format}
\bibliography{reference}

\appendix

\section{Experiment Dataset Description}
\label{app:datasets}
\begin{figure}[t]
    \centering
    \includegraphics[width=\linewidth]{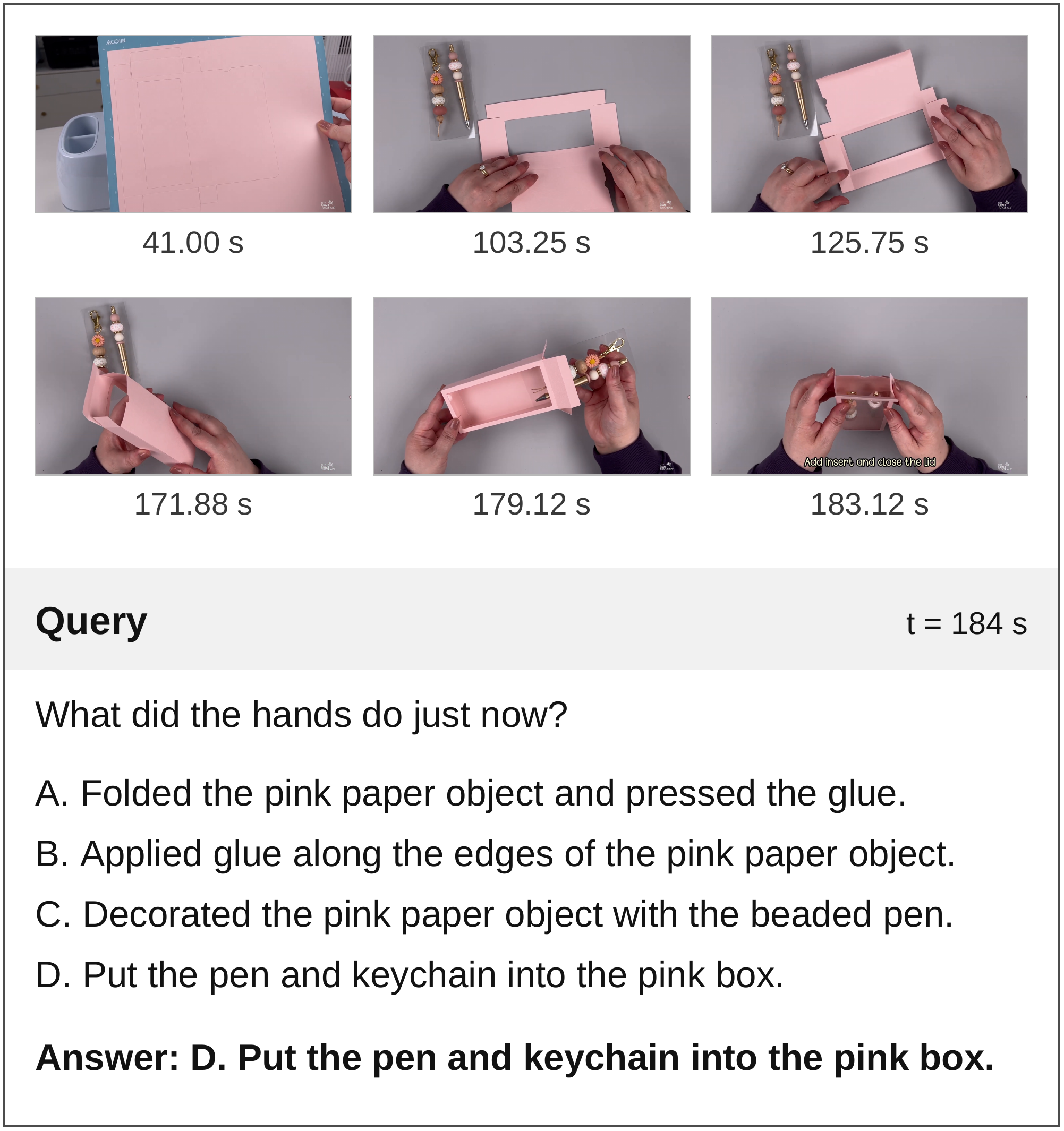}
    \vspace{-0.25in}
    \caption{An illustrative example from StreamingBench.}
    \label{fig:streamingbench_example}
\end{figure}

\textbf{StreamingBench.}
StreamingBench~\cite{streamingbench} is designed to evaluate the streaming video understanding capabilities of VideoLLMs.
It contains 900 videos and 4,500 human-curated question-answer pairs, with video durations ranging from 3 seconds to 24 minutes.
Each video contains five questions associated with different timestamps, requiring models to generate responses based on the video content available up to each query time.
In our experiments, we primarily use the Real-Time Visual Understanding subset, which contains 500 videos and 2,500 questions spanning 10 tasks:
Object Perception (OP) for object identification, Causal Reasoning (CR) for cause-and-effect analysis, Clips Summarization (CS) for video segment summarization, Attribute Perception (ATP) for attribute recognition, Event Understanding (EU) for event comprehension, Text-Rich Understanding (TR) for textual content interpretation, Prospective Reasoning (PR) for future event prediction, Spatial Understanding (SU) for spatial relationship reasoning, Action Perception (ACP) for action recognition, and Counting (CT) for object and action counting. 
Fig.~\ref{fig:streamingbench_example} illustrates an example from StreamingBench, where queries are associated with specific timestamps in a video stream.

\textbf{Video-MME.}
Video-MME~\cite{fu2025video} is a comprehensive benchmark
for evaluating video understanding capabilities across
diverse video content and temporal durations.
It contains 900 videos with a total duration of 254 hours
and 2,700 human-annotated multiple-choice questions.
The videos cover six major domains, including knowledge,
film and television, sports competition, artistic performance,
life records, and multilingual content, further divided
into 30 fine-grained categories.
The questions span 12 task types, covering object and
action recognition, attribute perception, spatial and
temporal understanding, reasoning, counting, and
information synopsis.
Video-MME divides videos into three groups according
to their durations: Short (less than 2 minutes),
Medium (4--15 minutes), and Long (30--60 minutes).
In our experiments, subtitle information is not used.

\textbf{LongVideoBench.}
LongVideoBench~\cite{wu2024longvideobench} is designed
to evaluate long-context video understanding and
temporal reasoning capabilities.
It comprises 3,763 videos and 6,678 human-annotated
multiple-choice questions, with video durations ranging
from several seconds to approximately one hour.
The benchmark contains 17 task categories organized
into two levels: Perception and Relation.
Perception tasks require identifying specific video
moments and recognizing objects, events, and attributes,
while Relation tasks involve reasoning across multiple
video moments, including temporal ordering, object
tracking, and attribute changes.
In our experiments, we use only video frames as inputs,
without incorporating audio or subtitle information.

\section{Implementation Details}
\label{app:implementation}
For the main experiments, we set the cloud memory compression budget to $T=9$ visual tokens per scene unit. 
The cloud memory is constructed by concatenating the compressed visual tokens of successive scene units in temporal order, without introducing additional long-term memory management mechanisms.
For memory-conditioned entropy-based routing, we fit GMMs with two components for consistent queries and one component for inconsistent queries, matching the numbers of peaks observed in their respective empirical entropy distributions.
For memory-guided online DPP-based frame selection, the pairwise similarity between distinct auxiliary frame-variation vectors is set to $\rho=0.99$, allowing multiple frames to be selected from the same scene unit while avoiding identical item representations.
In our implementation, the vision encoder and multimodal projector are deployed on the mobile device, while the VideoLLM backbone is hosted on the cloud server.
All evaluated VideoLLMs use greedy decoding for response generation.

\begin{figure*}[t]
    \centering
    \includegraphics[width=\textwidth]{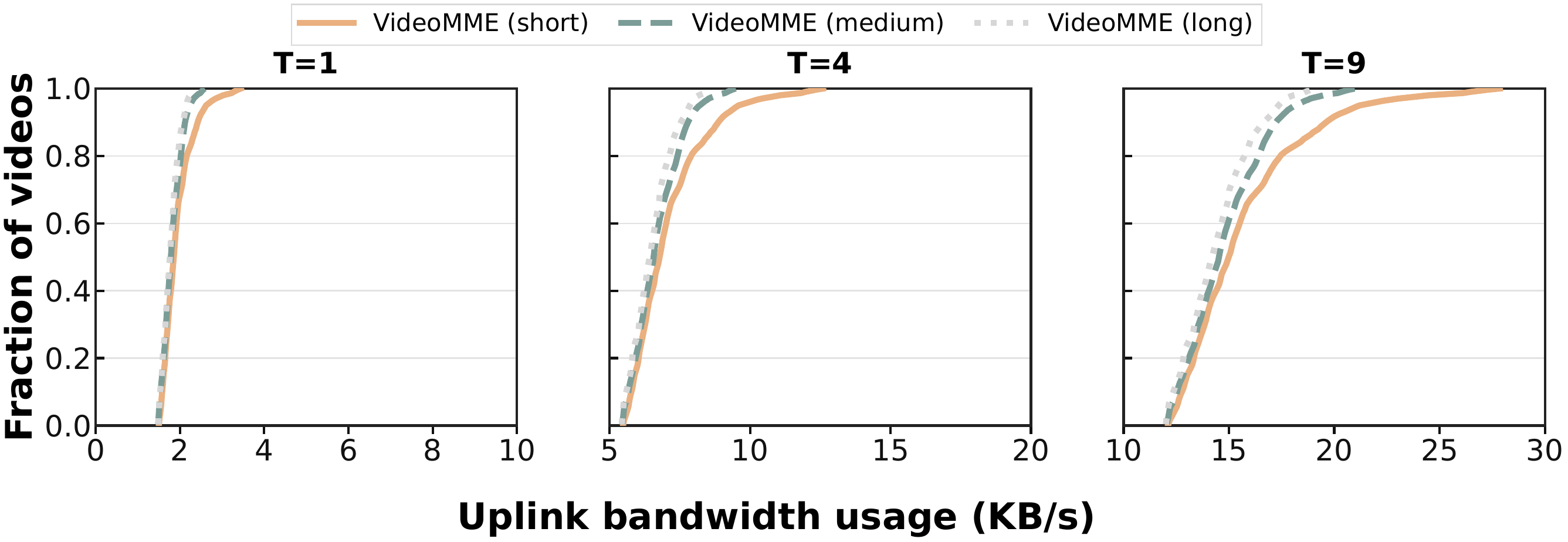}
    \caption{CDF of the upload bandwidth usage of memory synchronization on Video-MME with Qwen2-VL under different compression budgets $T$.}
    \label{fig:memory_upload_overhead_cdf}
\end{figure*}

\section{Memory Synchronization Overhead Analysis}
\label{app:memory_overhead}

We analyze the computational and communication overhead of the memory synchronization process to evaluate its feasibility on resource-constrained mobile devices.
First, we measure the uplink bandwidth required for synchronizing cloud memory under different compression budgets $T \in \{1, 4, 9\}$.
Fig.~\ref{fig:memory_upload_overhead_cdf} presents the cumulative distribution of uplink bandwidth usage across videos of different durations on Video-MME using Qwen2-VL.
The results show that the required bandwidth remains consistently low across all video durations and compression budgets.
Even with the largest compression budget ($T=9$), memory synchronization requires no more than 30~KB/s of uplink bandwidth.
This indicates that continuously maintaining the cloud memory introduces limited communication overhead, leaving sufficient bandwidth for transmitting additional
visual evidence when required.

We further examine the computational overhead of visual encoding on the mobile device.
Our measurements show that the vision encoder achieves a processing throughput of approximately 0.6 FPS on the NVIDIA Jetson TX2 NX.
Since \textit{Muse} encodes only one representative frame per scene unit, the computational workload depends primarily on the frequency of scene unit generation rather than the original video frame rate.
To bound this workload, we set the minimum scene duration to 2 seconds, limiting the sustained encoding workload to at most 0.5 FPS.
This rate remains below the measured encoding throughput of 0.6 FPS, allowing the device to process representative frames without sustained computational backlog under the evaluated setting.
Moreover, the minimum scene duration can be adjusted to accommodate devices with lower processing throughput, enabling \textit{Muse} to operate under more stringent computational constraints.
Together, these results demonstrate that \textit{Muse} can maintain the memory synchronization process with modest computational and communication overhead, supporting its practical deployment on resource-constrained mobile devices.

\section{Frame Transmission Avoidance Analysis of
Memory-Conditioned Entropy-Based Routing}
\label{app:transmission_avoidance}

\begin{figure}[t]
    \centering
    \includegraphics[width=\linewidth]{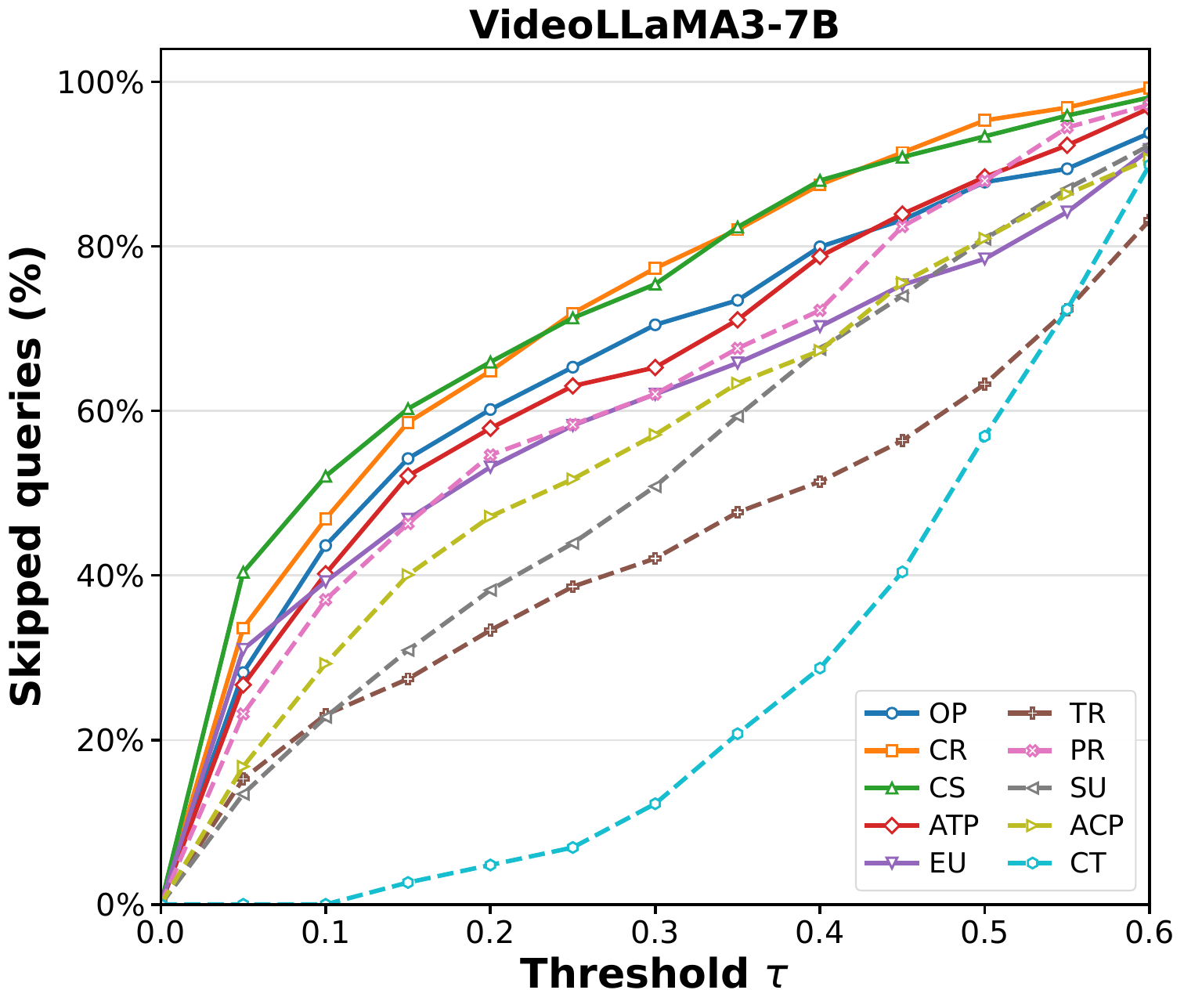}
    \caption{Fraction of queries bypassing additional frame
    transmission across different StreamingBench tasks
    under varying routing thresholds $\tau$.}
    \label{fig:streamingbench_skip_ratio}
\end{figure}

We further investigate the effectiveness of memory-conditioned
entropy-based routing by analyzing the fraction of queries
that bypass additional frame transmission across different
tasks in StreamingBench.
Specifically, we vary the routing threshold $\tau$ and
measure the proportion of queries that can be served
directly from cloud memory without additional frame uploads.
As illustrated in Fig.~\ref{fig:streamingbench_skip_ratio},
the fraction of queries bypassing frame transmission
increases with $\tau$, as more queries are routed to
memory-based response generation.
However, the bypass ratios exhibit noticeable variations
across different tasks, reflecting their distinct
requirements for visual information.
In particular, tasks requiring fine-grained visual evidence,
such as Counting (CT) and Text-Rich Understanding (TR),
exhibit relatively lower bypass ratios, as detailed
object information and textual content may not be
adequately preserved in the compressed cloud memory.
In contrast, Causal Reasoning (CR) and Clips Summarization (CS)
achieve higher bypass ratios, indicating that their queries
can more frequently be addressed using coarse-grained
semantic information retained in the cloud memory.
These results further support our observation that
many queries can be served without additional frame
transmission, while highlighting the ability of
memory-conditioned entropy-based routing to adapt
frame retrieval decisions to different query requirements.

\section{Latency Analysis of Memory-Guided Online DPP-based Frame Selection}
\label{app:dpp_latency}

\begin{figure}[t]
    \centering
    \includegraphics[width=\linewidth]{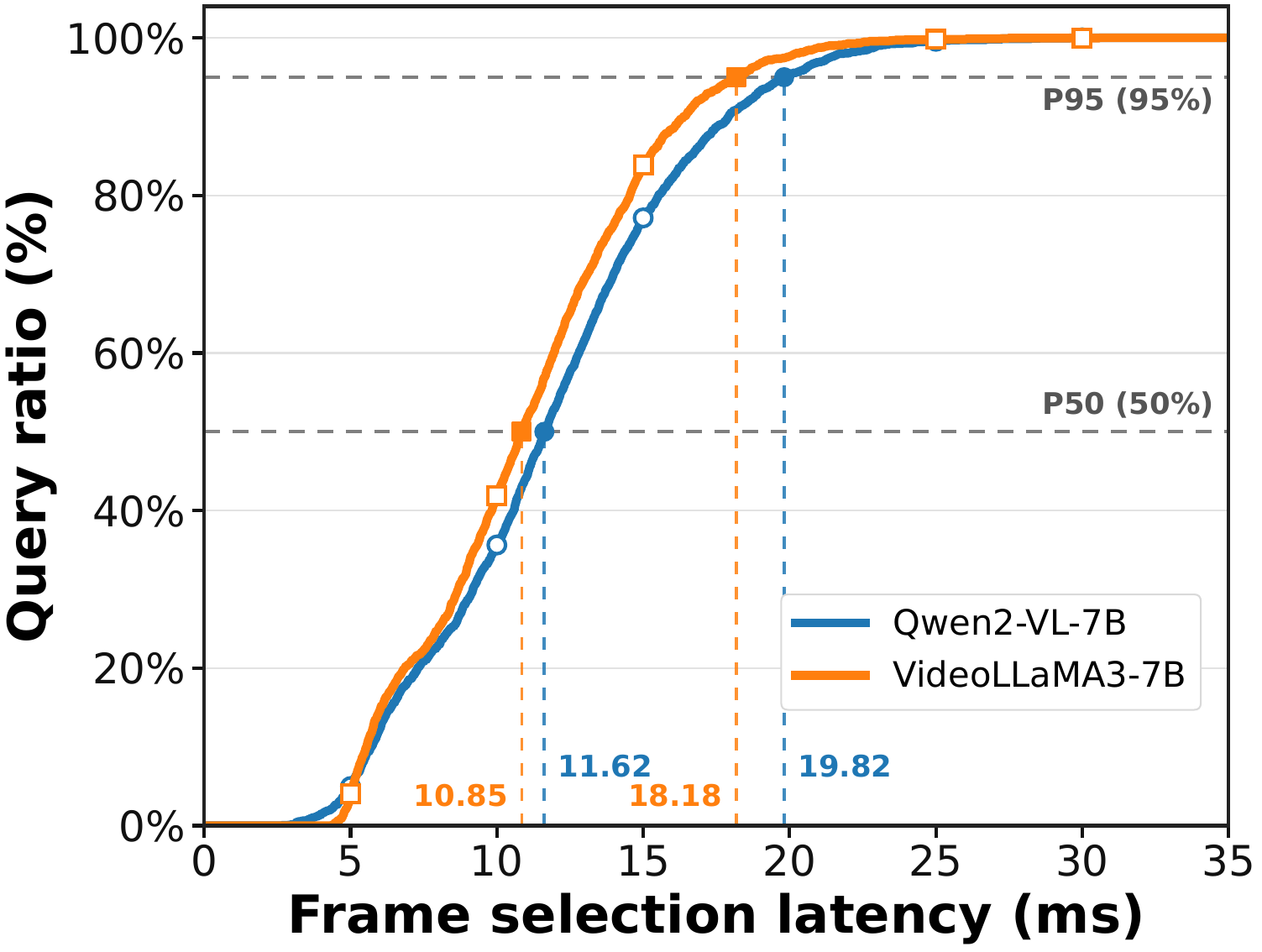}
    \vspace{-3pt}
    \caption{CDF of memory-guided
    online DPP-based frame selection latency using
    Qwen2-VL and VideoLLaMA3.}
    \label{fig:dpp_selection_latency}
\end{figure}

We further evaluate the computational overhead of
memory-guided online DPP-based frame selection to
examine its impact on end-to-end response latency.
Fig.~\ref{fig:dpp_selection_latency} presents the
cumulative distribution of device-side frame selection
latency using Qwen2-VL and VideoLLaMA3.
The median selection latency is only 11.62\,ms
and 10.85\,ms for Qwen2-VL and VideoLLaMA3,
respectively.
Even at the 95th percentile, the selection latency
remains below 20\,ms for both VideoLLM backbones.
Compared with the end-to-end response latency of
several seconds, this overhead is negligible,
indicating that the proposed DPP-based frame selection
introduces minimal computational delay.
These results demonstrate that diversity-aware
frame selection can be efficiently performed on
resource-constrained mobile devices.

Moreover, the online nature of our DPP-based frame
selection enables a select-and-upload pipeline
that further reduces its impact on response latency.
Unlike approaches that complete frame selection
before initiating transmission, \textit{Muse}
can immediately upload each selected frame while
continuing to select subsequent frames.
This allows the computation of subsequent frame
selections to overlap with the transmission of
previously selected frames, avoiding the need
to sequentially execute the entire selection
and transmission processes.
Under bandwidth-constrained conditions, where
frame transmission typically dominates response
latency, such pipelining can further hide the
computational overhead of frame selection.
Together, these results highlight the efficiency
of memory-guided online DPP-based frame selection
and its suitability for low-latency online video
understanding on mobile devices.

\section{Theoretical Analysis of Expanded DPP Item Construction}
\label{app:dpp_analysis}

We provide a theoretical analysis of the expanded DPP item construction to demonstrate that multiple items from the same scene unit can be jointly selected without causing the corresponding DPP kernel submatrix to become singular.
Recall that each scene unit $\pi_i$ is expanded into $M$ DPP items.
Consider selecting $r$ distinct expanded items from the same scene unit $\pi_i$, where $1\leq r\leq M$.
Since these items share the same normalized scene feature, their pairwise similarity is determined solely by the auxiliary vectors:
\begin{equation}
    \mathbf{z}_{m,i}^\top\mathbf{z}_{m',i}
    =
    \begin{cases}
        1, & m=m',\\
        \rho, & m\neq m'.
    \end{cases}
\end{equation}

Consequently, the similarity matrix of these $r$ items can be expressed as
\begin{equation}
    \mathbf{S}_r
    = (1-\rho)\mathbf{I}_r
    + \rho\mathbf{1}_r\mathbf{1}_r^\top,
\end{equation}
where $\mathbf{I}_r$ is the $r$-dimensional identity matrix and $\mathbf{1}_r$ is the all-ones vector.
The eigenvalues of $\mathbf{S}_r$ are $1+(r-1)\rho$ with multiplicity one and $1-\rho$ with multiplicity $r-1$. 
Therefore, its determinant is
\begin{equation}
    \det(\mathbf{S}_r)
    =
    (1-\rho)^{r-1}
    \bigl(1+(r-1)\rho\bigr).
\end{equation}
Since $\rho\in[0,1)$, we have
\begin{equation}
    \det(\mathbf{S}_r)>0,
    \qquad 1\leq r\leq M.
\end{equation}

Furthermore, all expanded items from the same scene unit share the same quality score $q_i$.
According to the DPP kernel construction $\mathbf{K}=\mathrm{diag}(\mathbf{q}) \mathbf{S}\mathrm{diag}(\mathbf{q})$, the determinant of the kernel submatrix
corresponding to these $r$ items is
\begin{equation}
    \det(\mathbf{K}_r)
    =
    q_i^{2r}(1-\rho)^{r-1}
    \bigl(1+(r-1)\rho\bigr).
\end{equation}

For any $q_i>0$ and $\rho\in[0,1)$, this determinant is strictly positive.
Thus, selecting multiple expanded items from the same scene unit is not prohibited by
the DPP determinant objective.
In contrast, directly duplicating identical item representations corresponds to $\rho=1$,
which yields a zero determinant whenever $r>1$.

This analysis establishes that the proposed expanded item construction permits multiple-frame selection from the same scene unit while retaining the diversity-aware property of the DPP objective.
The actual selection depends on the quality scores and similarities among candidate items.

\end{document}